\documentclass[aps,prd,twocolumn,superscriptaddress,nofootinbib,floatfix]{revtex4-2}

\usepackage{amsmath,amssymb}
\usepackage{graphicx}
\usepackage{booktabs}
\usepackage[colorlinks=true,linkcolor=blue,citecolor=blue,urlcolor=blue]{hyperref}
\usepackage{orcidlink}

\newcommand{\abinv}{\,\mathrm{ab}^{-1}}
\newcommand{\BR}{\mathrm{BR}}
\newcommand{\mrec}{m_{\mathrm{rec}}}
\newcommand{\mll}{m_{\ell\ell}}
\newcommand{\ee}{e^+e^-}
\newcommand{\GeV}{\,\mathrm{GeV}}
\newcommand{\fb}{\,\mathrm{fb}}

\begin{document}
	
	\title{Looking for the unexpected in Higgs decays:\\
		a signal-agnostic machine-learning search for exotic Higgs decays at FCC-ee}
	
	\author{Rameswar Sahu\,\orcidlink{0000-0001-6587-951X}}
	\email{rameswars@iitk.ac.in}
	\affiliation{Department of Physics, Indian Institute of Technology Kanpur, Uttar Pradesh 208016, India}
	
	\date{\today}

\begin{abstract}
	At a future electron-positron Higgs factory such as FCC-ee, Higgs bosons produced together with a
	$Z$ boson that decays into electrons or muons can be identified from the recoil mass alone, whatever
	the Higgs boson decays into. These events form an unbiased sample of Higgs decays, in which new
	physics could appear as rare exotic decays. Studies so far have searched for one exotic final state
	at a time. We propose and study a search that does not assume what the signal looks like. A
	classifier is trained to distinguish the tagged Higgs decays from a simulated Standard Model
	reference, without signal labels, and its output is turned into a calibrated counting test. With
	the full FCC-ee luminosity at 240~GeV, and with the uncertainty of the parton shower included, the
	test finds sixteen benchmark decays of very different topologies with a significance of three
	standard deviations at branching ratios between 0.14\% and 1.1\%. Its sensitivity comes mainly from
	features that describe the structure of the Higgs decay, rather than from the kinematics of the
	event as a whole. The test is robust against the mismodelling allowed by existing data, provided
	that the charged-particle multiplicity of Higgs decays is modelled to about 3\% and the track
	impact-parameter resolution is calibrated to a similar level. A classifier that knows the signal
	reaches branching ratios smaller by a median factor of 3.6, which measures the price of not knowing
	the signal.
\end{abstract}

\maketitle

\section{Introduction}
\label{sec:intro}

Does the Higgs boson decay into particles that we have not yet discovered? And if it does, how
would we notice such decays if we do not know in advance what they look like? These two questions
motivate the present study. The first asks whether such decays are plausible and where they could
be found; the second asks how to search for them without a model in mind.

The first question has a simple answer: such decays are well motivated. The Higgs boson couples only
weakly to the light states of the Standard Model (SM), and its total width is therefore very narrow,
$\Gamma_h\simeq4$~MeV. A narrow width means that a new decay channel does not have to be strong to
matter. Even a weak coupling to new light particles can give them a sizeable share of all Higgs
decays. Decays of this kind, into states outside the SM, are called \emph{exotic}. They arise
naturally in many extensions of the SM, because the operator $H^\dagger H$ is the lowest-dimension
gauge-invariant operator through which a hidden sector can couple to the SM, the so-called Higgs
portal~\cite{Patt:2006fw}. Extended scalar sectors with an additional light pseudoscalar give decays
$h\to aa$; models of dark matter and of dark sectors give decays into invisible or partly invisible
states; and in hidden-valley or dark-QCD scenarios the Higgs boson decays into a shower of dark
hadrons~\cite{Strassler:2006im,Strassler:2006ri}. Broad surveys of these possibilities are given in
Refs.~\cite{Curtin:2013fra,Cepeda:2021rql}.

At present the LHC constrains exotic decays in two complementary ways. Dedicated searches target
individual final states, one at a time~\cite{Cepeda:2021rql}. Global fits of the Higgs couplings take
the opposite approach: they do not look at the exotic final state at all, but infer from the measured
channels how much of the Higgs width could go into states that these channels do not see. Assuming
that the couplings to the weak bosons do not exceed their SM values, ATLAS finds that this branching
ratio is below $0.12$ at 95\% confidence level~\cite{ATLAS:2022vkf}, and CMS finds it to be below
$0.16$~\cite{CMS:2022dwd}. In other words, more than one Higgs boson in ten could still decay into
something new. The high-luminosity LHC will improve both kinds of constraints~\cite{Cepeda:2019klc},
but exotic decays with branching ratios of a few per cent or less, into final states that no
dedicated search covers, will remain largely unexplored.

A future $\ee$ Higgs factory operating at $\sqrt s\simeq240\GeV$, such as
FCC-ee~\cite{FCC:2025lpp} or CEPC~\cite{CEPCStudyGroup:2018ghi,An:2018dwb}, is the natural place to
close this gap~\cite{Altmann:2025feg}. At this energy, FCC-ee will produce about $2\times10^6$ Higgs
bosons through $\ee\to Zh$. The decisive advantage of the lepton collider lies in how these Higgs
bosons can be identified. When the $Z$ boson decays into a pair of electrons or muons, the
four-momentum of the pair, together with the known collision energy, fixes the mass of whatever
recoils against it. This recoil mass peaks at the Higgs mass, whatever the Higgs boson decays into.
The recoil-tagged events therefore form an unbiased sample of Higgs decays, in which any exotic decay
appears with its true branching ratio. The same property underlies the model-independent measurement
of the $Zh$ cross section~\cite{Li:2025kjy}, and through it a global fit of the Higgs couplings that
is expected to constrain decays into untagged states to about $1\%$ at
FCC-ee~\cite{deBlas:2019rxi}. The idea of tagging a scalar by its recoil, independently of its decay,
is itself not new: it was already used at LEP in searches for new scalar
bosons~\cite{OPAL:2002ifx}, and it has been studied for the same purpose at linear
colliders~\cite{Wang:2020lkq}.

Within this clean sample, exotic decays have so far been studied one final state at a
time~\cite{Liu:2016zki,Cazzaniga:2025piw,Ripellino:2024iem,Senol:2026ipa,Gallen:2026vko,
	Brudnowski:2026fms,Ai:2025cpj}. Each of these targeted studies reaches excellent sensitivity for the
signal it assumes. The difficulty is the number of signals one would have to assume. The decay
chains, the masses of the new states, their lifetimes and their final states can all vary, and no
programme of dedicated analyses can cover every combination. A signal that differs from every
benchmark could therefore pass unnoticed. Between the two existing approaches there is thus a gap.
The global fit sees any exotic decay, but only at the per-cent level; the dedicated searches reach far
smaller branching ratios, but see only the signal they were designed for. What is missing is a test
that is sensitive to any change in the distribution of the Higgs decays, at a level well below the
global fit.

How to build such a test is the second of our questions, and the subject of this paper. A natural
tool is machine-learning anomaly detection, a family of methods in which the signal is not
specified~\cite{Kasieczka:2021xcg,Belis:2023mqs}. Two broad strategies have been developed, mostly
for the LHC. In weak supervision~\cite{Metodiev:2017vrx,Collins:2018epr,Hallin:2021wme}, a classifier
learns to separate a region where a signal may sit from a background region, which is usually taken
from the sidebands of a resonance. In goodness-of-fit tests based on learned likelihood
ratios~\cite{DAgnolo:2018cun,Grosso:2023scl}, a classifier instead compares the data with a reference
sample that describes the expected background. Methods of this kind have already been used in
experimental searches at the LHC~\cite{ATLAS:2020iwa,CMS:2024nsz,ATLAS:2023azi}. 
The work closest to ours
applies weak supervision to events in which a Higgs boson is produced together with additional
activity~\cite{Cheng:2025qhg,Cheng:2026iiu}. Anomaly detection has also been
proposed for selecting exotic Higgs decays at the trigger level~\cite{Roche:2023int}. At $\ee$ colliders, weak
supervision has been studied with radiative-return events~\cite{Gonski:2021jek}, and an algorithm
built on anomaly detection has been proposed for neutral triple gauge couplings~\cite{Yang:2021kyy}.
To our knowledge, however, no study has yet applied a signal-agnostic method to the recoil-tagged
sample of Higgs decays at a Higgs factory.

The $\ee\to Zh$ sample is, in two respects, unusually well suited to such a search. First, because the Higgs
tag does not depend on the decay, the sample is unbiased by construction, and any exotic decay is
present in it. Second, the backgrounds to the recoil tag are electroweak processes with well-known
rates, and the clean environment of a lepton collider makes it realistic to simulate the whole sample.
The second point decides which kind of test we can use. The SM Higgs decays occupy the very region in
which any exotic decay would appear, so there is no signal-free sideband from which to take their
distribution. The reference must therefore come from simulation, and the test is of the
goodness-of-fit type: it compares the data with a simulated SM reference.

These same features also define the three difficulties that the test has to overcome, and much of
this paper is organised around them. The first is the reliance on simulation. The SM Higgs decays
must be predicted including the parton shower and the hadronisation of their decay products, and a
test that compares data with simulation can mistake an imperfect simulation for new physics. We
therefore include the uncertainty of the parton shower in the test itself, and we measure how the
test reacts to a different event generator, to a different description of initial-state radiation,
to a mismodelled detector response and to the spread of the beam energy. The second difficulty is
statistical. A signal at a branching ratio of a few per mille contributes only a few hundred events
to a sample of about $1.7\times10^5$, and the classifier must find them without being told where
they are. The third difficulty is the price of generality itself: a test that does not know the
signal must be less sensitive than one that does. We quantify this price by training the same
classifier with the signal known.

With these difficulties in mind, we now describe what we have done. We train a classifier to
distinguish the recoil-tagged events from a simulated SM reference, without any signal labels, and
turn its output into a counting test whose significance is calibrated with pseudo-experiments. We
then evaluate this test on sixteen benchmark exotic decays with very different signatures: decays
into $b$ quarks, gluons, $\tau$ leptons, and photons together with gluons, through light
pseudoscalars; a dark shower; and a decay in which most of the energy goes into invisible particles.
The test is designed for Higgs decays with a visible final state, which may also contain photons or
invisible particles. Fully invisible decays, and decays without charged particles, are left to
dedicated searches.

Our main findings can be summarised as follows. The test reaches a significance of $3\sigma$ for
exotic branching ratios between $1.4\times10^{-3}$ and $1.1\times10^{-2}$, with the full simulation
of the backgrounds and with the parton-shower uncertainty included. Its sensitivity rests on features
that describe the structure of the Higgs decay; event-level quantities alone are not enough. The test
is stable under the variations of the simulation that existing data allow, provided that two
conditions are met: the charged multiplicity of the Higgs decays must be modelled to about
$2.5$--$3\%$, and the impact-parameter resolution of the tracks must be calibrated to about $3\%$.
Finally, the price of generality is moderate. Compared with a classifier that knows the signal, the
signal-agnostic test needs a branching ratio larger by a median factor of $3.6$. It is therefore less
sensitive than a dedicated search for the signal that search targets, but it covers all our
benchmarks, and signals that no one has targeted, with a single analysis.

The paper is organised as follows. Section~\ref{sec:samples} describes the recoil-mass tag, the
simulated samples and the event selection. Section~\ref{sec:method} introduces the anomaly-detection
method and the statistical test, and Sec.~\ref{sec:benchmarks} the benchmark signals.
Section~\ref{sec:results} presents the sensitivity of the test, and Sec.~\ref{sec:systematics}
studies its robustness against mismodelling. Section~\ref{sec:comparison} compares the test with a supervised search, with dedicated
projections and with the global fit of the Higgs couplings, and Sec.~\ref{sec:conclusions}
summarises our conclusions. Two appendices list the settings of the method and show how the results depend on the
choice of thresholds.

\section{Recoil-mass tag and simulated samples}
\label{sec:samples}

Before we can search for anything unusual in the Higgs decays, we need to know precisely which
events the search looks at, and what the SM predicts for them. This section builds
that sample step by step. We begin with the recoil-mass tag, which selects the Higgs bosons, and with
the spread of the beam energy, which limits how sharply the tag can work. We then describe how the
SM processes are simulated, how the events are selected, and which processes remain in the sample at
the end.

\subsection{The recoil-mass tag}
We consider the process $\ee\to Zh$ at $\sqrt s=240\GeV$, with the $Z$ boson decaying into $e^+e^-$
or $\mu^+\mu^-$, and an integrated luminosity of $10.8\abinv$~\cite{FCC:2025lpp}. Because the
energy and momentum of the initial state are known, the four-momentum of the dilepton system,
$p_{\ell\ell}=(E_{\ell\ell},\vec p_{\ell\ell})$, is enough to determine the mass of everything that
recoils against the $Z$ boson,
\begin{equation}
	\mrec^2=\big(\sqrt s-E_{\ell\ell}\big)^2-|\vec p_{\ell\ell}|^2
	= s-2\sqrt s\,E_{\ell\ell}+\mll^2 .
	\label{eq:recoil}
\end{equation}
In $Zh$ events, this recoil mass peaks at the Higgs mass, whatever the Higgs boson decays into. The
whole study rests on this property: the Higgs boson is found without looking at its decay.

The peak is not perfectly sharp. Initial-state radiation (ISR) carries away part of the beam energy
before the collision, so the effective collision energy is lower than the nominal $\sqrt s$ that
enters Eq.~\eqref{eq:recoil}. The recoil mass is then overestimated, and the distribution acquires a
tail towards larger values. With the two $Z$ leptons identified, we call everything else in the event
the recoil system. In a $Zh$ event, the recoil system is the Higgs decay, together with any ISR photon
that reaches the detector. It is the recoil system, and only the recoil system, that the anomaly test
examines.

\paragraph*{Beam-energy spread.} A second effect blurs the recoil mass. The energies of the two beams
are not exactly fixed but spread around their nominal values, and this spread smears the true
$\sqrt s$ from event to event. We take the FCC-ee value of $0.185\%$ per beam at
$240\GeV$~\cite{FCC:2025lpp,Eysermans:2026abl}. This corresponds to $222\,$MeV per beam, or to a
Gaussian spread of $\sigma_{\sqrt s}=314\,$MeV on the centre-of-mass energy.

We apply this spread at the analysis level rather than in the event generators. For every event, the
collision energy assumed in the analysis is shifted by a random amount
$\delta\sim\mathcal N(0,\sigma_{\sqrt s})$. This shifted energy enters the recoil mass of
Eq.~\eqref{eq:recoil} and the missing four-momentum, which is the initial four-momentum
$(\sqrt s,\vec 0\,)$ minus the sum of the visible particles. For these quantities, the shift is
equivalent to an event that was produced at a slightly different energy but is analysed with the
nominal one, which is exactly the situation in a real experiment. The random shifts are fixed by the seed of each
generated file, so every result can be reproduced. We chose this treatment for two reasons. First, we
could not use the beam-energy spread built into \textsc{Pythia}: in our tests its combination with
the lepton PDFs that describe ISR reduced the $Zh$ cross section by more than $40\%$. Second, a
treatment at the analysis level is the same for all generators, which matters when we later compare
them.

The shift $\delta$ enters three of the features used later: the recoil mass, the missing energy and
the missing mass squared. Its effect on the recoil peak is modest. It broadens the $Zh$ peak by
$\sigma_{\sqrt s}(\sqrt s-E_{\ell\ell})/\mrec\simeq0.34\GeV$. We neglect the effect of the slightly
different true collision energy on the event kinematics and on the cross sections, which is of order
$0.1\%$. Three further features of the beams are not simulated at all: the beamstrahlung tail of the
luminosity spectrum, the $30\,$mrad crossing angle of the beams, and the smearing of the interaction
point. We return to these limitations in Sec.~\ref{sec:bes}, where we also test how precisely the
spread must be known.

\subsection{Event generation and detector simulation}
\label{sec:generation}
With the tag defined, we turn to the simulation of the events. Most samples are produced with a single
generator. The SM $Zh$, $ZZ$, $WW$ and $s$-channel $\gamma^*/Z$ samples, and all benchmark signals,
are generated with \textsc{Pythia}~8.312~\cite{Bierlich:2022pfr} and its default Monash
tune~\cite{Skands:2014pea}. The simulation includes QED ISR through the leading-logarithmic lepton
PDFs of \textsc{Pythia}, final-state QED and QCD showers, and hadronisation. Bhabha scattering ($s$
and $t$ channel) is the one exception. It is generated with
\textsc{Whizard}~3.2.0~\cite{Kilian:2007gr,Moretti:2001zz}, whose ISR includes the transverse
momentum of the photons, and the events are then showered and hadronised by the same
\textsc{Pythia} setup (Sec.~\ref{sec:smsamples}).

Two further $Zh$ samples are produced with other generators. They are not part of the reference;
they serve only to test how the method reacts to a different simulation
(Sec.~\ref{sec:generators}). The first is generated with
\textsc{Herwig}~7.3.0~\cite{Bellm:2015jjp,Bewick:2023tfi}, which differs from \textsc{Pythia} in its
ISR, parton shower, hadronisation and hadron decays. The second is generated with \textsc{Whizard}
and showered by our \textsc{Pythia} setup, so it differs from the nominal sample only in the hard
process and in the ISR model.

All events then pass through a simulation of the detector. We use
\textsc{Delphes}~3.5.2pre02~\cite{deFavereau:2013fsa} with its card for the IDEA detector
concept~\cite{IDEAStudyGroup:2025gbt}. This version corrects the fit of tracks that cross no
measurement layer of the tracker, which earlier versions mishandled. We make two small changes of our
own. The first concerns the very rare track, about one in $10^5$ to $10^6$ events, whose covariance
matrix is numerically not positive definite: \textsc{Delphes} would stop the job, and we instead
smear the track with the closest valid covariance matrix. All other tracks are smeared with the default Delphes setup. The second change declares the stable dark-sector particles of benchmark B5
(Sec.~\ref{sec:benchmarks}) invisible in the card. Since these particles never occur in SM events,
this line has no effect on the SM samples.

\paragraph*{Generator-level filter.} Simulating every generated event in the detector would be
wasteful, because most background events can never pass the selection. Examples are $\ee\to WW$ with
hadronic decays and $\gamma^*/Z\to f\bar f$ without hard photons. To avoid simulating and storing
such events, we test each generated event with a loose filter on its generator-level final state, and
pass only the accepted events to \textsc{Delphes}. The filter requires an opposite-sign same-flavour
pair of electrons or muons with $E_\ell>5\GeV$ and $|\cos\theta_\ell|<0.98$, with $60<\mll<120\GeV$
and $95<\mrec<175\GeV$ (computed with the nominal $\sqrt s$). It also requires a recoil system with a
visible energy above $10\GeV$ and at least one charged particle. Neutrinos and particles with
$|\cos\theta|>0.98$ are not counted in the recoil system.

Every requirement of the filter is looser than the corresponding cut of the selection, so the filter
does not bias the selected sample; it only saves computing time. Events are generated until a fixed
number $N_{\rm acc}$ is accepted. If
$N_{\rm tried}$ events were generated with a generator cross section $\sigma_{\rm gen}$, the sample
corresponds to the filtered cross section $\sigma_{\rm filt}=\sigma_{\rm gen}N_{\rm acc}/N_{\rm
	tried}$ and to the equivalent luminosity $L_{\rm equiv}=N_{\rm acc}/\sigma_{\rm filt}$. The same
filter is applied to the \textsc{Herwig} and \textsc{Whizard} events, so that all samples are
treated alike.

\subsection{Standard Model samples}
\label{sec:smsamples}
Table~\ref{tab:samples} lists the SM samples, and we now describe them in turn, starting with the
most important one. The nominal $Zh$ sample contains all SM Higgs decays and all $Z$ decays; the
generator filter then picks out the $Z\to ee,\mu\mu$ candidate. We deliberately do not restrict the
$Z$ decays in the generator, because in \textsc{Pythia} such a restriction would also apply to the
$Z$ bosons from $h\to ZZ^*$ and $h\to Z\gamma$, and would distort these Higgs decays. As a
consequence, the selected sample also contains a small fraction of events in which the two leptons
come from the Higgs decay itself. Such events are a genuine SM background of the recoil tag, and we
keep them.

\paragraph*{Normalisation of the $Zh$ sample.} The $Zh$ yield is normalised to
$\sigma(Zh)\,\BR(Z\to ee,\mu\mu)$. While checking this normalisation, we found that
\textsc{Pythia}~8.312 does not produce the $Z$ decay channels in the proportions given by its own
branching-ratio table. The cause lies in how its process \texttt{HiggsSM:ffbar2HZ} generates the
$Z$ decay. It first picks a decay channel according to the table, and only then imposes the angular
distribution of the decay products, by accepting or rejecting the event. The probability of
acceptance differs from channel to channel, so the channels of the accepted events no longer follow
the table. The total cross section is not affected; only the share of the channels is. In a
dedicated sample of $3\times10^6$ events, the decay $Z\to ee,\mu\mu$ occurs in $7.062\%$ of the
events, instead of the $6.710\%$ of the table.

The size of this distortion depends on the kinematics of the event. Without ISR the fraction rises
to $7.28\%$, while for $\ee\to Z$ at the $Z$ pole it is close to the table value ($6.59\%$). We
therefore correct the yield with the fraction measured in our own configuration, at $240\GeV$ with
ISR: every event of the \textsc{Pythia} $Zh$ samples is given the weight $0.9507\pm0.0021$. A single
weight per event is sufficient, because $98.9\%$ of the selected $Zh$ events contain a produced
$Z\to ee,\mu\mu$ decay; the remaining events, in which the leptons come from the Higgs decay, change
the yield by less than $0.1\%$. After the correction, the $Zh\to\ell\ell h$ cross section is
$13.50\fb$, in agreement with the $13.54\fb$ of \textsc{Whizard}. The other $Zh$ samples need no such
correction: \textsc{Herwig} and \textsc{Whizard} decay the $Z$ boson themselves, and the benchmark
samples are generated with $Z\to ee,\mu\mu$ only and normalised directly to
$\sigma(Zh)\,\BR(Z\to ee,\mu\mu)$ (Sec.~\ref{sec:benchmarks}).

\paragraph*{Other processes.} The remaining backgrounds are simpler to describe. The $ZZ$ sample is
\textsc{Pythia}'s $\ee\to(\gamma^*/Z)(\gamma^*/Z)$ with all decays and $m_{\gamma^*}>10\GeV$. Besides
genuine $ZZ$ production, it therefore contains, at the level of the matrix element, final states in
which one or both bosons are virtual photons, such as $\ee\to Z\gamma^*$. Its cross section is
$1.36\,$pb in total, of which $1.05\,$pb is $ZZ$. The $\tau\tau$ sample uses \textsc{Pythia}'s
default, fully spin-correlated $\tau$ decays~\cite{Ilten:2012zb}. All samples are generated with
disjoint random seeds, so that no two samples share events.

Nine further samples, listed in the lower part of Table~\ref{tab:samples}, are not part of the
reference either. They provide the modelling uncertainty and the stress tests of
Sec.~\ref{sec:systematics}. Three of them are $Zh$ samples that change one aspect of the
\textsc{Pythia} model at a time. In two, the strong coupling of the final-state shower is lowered
from its default value of $0.1365$ to $0.130$ or raised to $0.143$; in the third, the Lund
fragmentation parameters are lowered from $a=0.68$, $b=0.98$ to $a=0.60$, $b=0.90$. The next two are
the \textsc{Herwig} and \textsc{Whizard} $Zh$ samples described above. The last four repeat the Bhabha
and $\gamma^*/Z\to\mu\mu$ samples, each with the starting scale of the \textsc{Pythia} showers
multiplied by $0.5$ and by $2$. We explain in Sec.~\ref{sec:twofermion} why this scale matters so
much for these two processes.

\paragraph*{Bhabha scattering.} Bhabha scattering needs particular care, because its cross section is
large and only a tiny fraction of its events resembles a $Zh$ event. We generate Bhabha events with
$30<m_{ee}<150\GeV$ and ISR with photon recoil. The polar-angle cut on the electron and the positron
is set to $10^\circ$, below the lepton acceptance of the selection ($|\cos\theta|<0.98$, i.e.\
$11.5^\circ$), so that it removes no event that the selection would keep. The \textsc{Whizard}
events are passed to \textsc{Pythia} in the Les Houches event format, with \textsc{Pythia}'s ISR
switched off, so that the ISR photons of \textsc{Whizard}, including their transverse momentum, are
kept. To avoid double counting, all $\ee\to\ee$ events come from this sample, and the
\textsc{Pythia} $s$-channel $\gamma^*/Z$ samples contain only $\mu\mu$ and $\tau\tau$ final states.

One might hope to save computing time with a tighter generator cut, but the selected Bhabha events
leave little room for one: the energy and the mass of their hard $\ee$ pair span $67$--$154\GeV$ and
$30$--$150\GeV$. A tighter cut would gain little and lose selected events, so we apply no further
restriction at the generator level. Instead, we generate a large sample, $3.6\times10^8$ events. It
gives $159\,914$ accepted events and an equivalent luminosity of $17.2\abinv$, so that each simulated
event represents $0.63$ expected events. The sample was produced in two parts, of $6\times10^7$ and
$3\times10^8$ events, whose filter efficiencies agree within $1.8$ standard deviations.

As a check of the whole setup, we also computed the Bhabha cross section with the cuts of the
corresponding sample of the FCC-ee central production~\cite{FCCconfig:Bhabha240}, which uses a
polar-angle cut of $15^\circ$. We obtain $8.615\pm0.015\,$pb, which is $3.7\%$ above the
$8.305\,$pb quoted for that sample~\cite{FCC:Winter2023}. The central sample was generated with
\textsc{Whizard}~2.8.5 and a beam-energy spread, so a small difference is not unexpected. It is
covered by the $5\%$ normalisation uncertainty that we assign to this background in
Sec.~\ref{sec:twofermion}.

\begin{table*}[t]
	\caption{Simulated samples at $\sqrt s=240\GeV$, with \textsc{Delphes}~3.5.2pre02 and the IDEA card:
		generator and process, cross section before ($\sigma_{\rm gen}$) and after ($\sigma_{\rm filt}$) the
		generator-level filter, number of accepted events, and equivalent luminosity. The analysis assumes
		$10.8\abinv$. The upper part forms the SM reference. The lower part is used for the modelling
		uncertainty and for the stress tests of Sec.~\ref{sec:systematics}. The \textsc{Pythia} $Zh$ samples
		are in addition weighted by $0.9507$ (see text). The Bhabha shower-scale variations reshower the
		first $6\times10^7$ \textsc{Whizard} events. $^\dagger$The \textsc{Herwig} rate is aligned to
		\textsc{Pythia}; its own cross section is $184.6\fb$.\label{tab:samples}}
	\begin{ruledtabular}
		\begin{tabular}{llcccc}
			Sample & Generator / process & $\sigma_{\rm gen}$ [pb] & $\sigma_{\rm filt}$ [fb] &
			$N_{\rm acc}$ & $L_{\rm equiv}$ [ab$^{-1}$] \\
			\hline
			$Zh$ (all decays) & \textsc{Pythia}, \texttt{ffbar2HZ} & $0.2012$ & $13.53$ & $400\,000$ & $29.6$ \\
			$ZZ$ & \textsc{Pythia}, \texttt{ffbar2gmZgmZ} & $1.361$ & $57.35$ & $1\,220\,000$ & $21.3$ \\
			$WW$ & \textsc{Pythia}, \texttt{ffbar2WW} & $16.36$ & $11.21$ & $120\,000$ & $10.7$ \\
			$\gamma^*/Z\to\mu\mu$ & \textsc{Pythia}, \texttt{ffbar2gmZ} & $4.458$ & $1.660$ & $230\,000$ & $139$ \\
			$\gamma^*/Z\to\tau\tau$ & \textsc{Pythia}, \texttt{ffbar2gmZ} & $4.454$ & $0.777$ & $9\,600$ & $12.4$ \\
			Bhabha ($s+t$) & \textsc{Whizard} & $20.99$ & $9.322$ & $159\,914$ & $17.2$ \\
			\hline
			$Zh$, FSR $\alpha_s=0.130$ & \textsc{Pythia} & $0.2012$ & $13.59$ & $150\,000$ & $11.0$ \\
			$Zh$, FSR $\alpha_s=0.143$ & \textsc{Pythia} & $0.2012$ & $13.45$ & $150\,000$ & $11.2$ \\
			$Zh$, Lund $a=0.60$, $b=0.90$ & \textsc{Pythia} & $0.2012$ & $13.51$ & $150\,000$ & $11.1$ \\
			$Zh$ & \textsc{Herwig}~7.3.0 & $0.2012^{\dagger}$ & $13.21$ & $152\,793$ & $11.6$ \\
			$Zh$ & \textsc{Whizard}~3.2.0 & $0.1969$ & $12.81$ & $146\,349$ & $11.4$ \\
			Bhabha, shower scale $\times0.5$ & \textsc{Whizard} & $20.99$ & $9.281$ & $26\,529$ & $2.86$ \\
			Bhabha, shower scale $\times2$ & \textsc{Whizard} & $20.99$ & $9.263$ & $26\,479$ & $2.86$ \\
			$\gamma^*/Z\to\mu\mu$, shower scale $\times0.5$ & \textsc{Pythia} & $4.458$ & $1.644$ & $75\,000$ & $45.6$ \\
			$\gamma^*/Z\to\mu\mu$, shower scale $\times2$ & \textsc{Pythia} & $4.458$ & $1.655$ & $75\,000$ & $45.3$ \\
		\end{tabular}
	\end{ruledtabular}
\end{table*}

\subsection{Event selection}
\label{sec:selection}
With the samples in hand, we now select the events, starting with the leptons that form the $Z$
candidate. Electrons and muons are taken from \textsc{Delphes}. The IDEA card stores the leptons
before its isolation module is applied, so we compute the isolation ourselves. The relative isolation
of a lepton is the scalar sum of the energies of all particle-flow candidates with $0.01<\Delta
R<0.5$ around it, divided by the lepton momentum. A lepton is selected if $p>20\GeV$,
$|\cos\theta|<0.98$, and its relative isolation is below $0.25$. Among the opposite-sign
same-flavour pairs of selected leptons, the one with the mass closest to $m_Z$ becomes the $Z$
candidate.

Once the $Z$ candidate is fixed, the recoil system is everything else: all particle-flow candidates
except the two $Z$ leptons. To remove the leptons cleanly, we identify each of them through its own
track, the particle-flow candidate of the same charge within $\Delta R<0.01$. Ideally each lepton is
matched to exactly one such track. This is almost always the case in the $Zh$ and benchmark samples,
where it holds in more than $99.9\%$ of the events. It holds slightly less often in the Bhabha and
$\gamma^*/Z\to\mu\mu$ samples ($98$--$99\%$) and in the $WW$ sample ($94$--$97\%$). When the matching
fails, it fails in one of two ways. Either no track is matched, and the lepton track remains in the
recoil system as an extra charged particle; or two tracks are matched, and a genuine track of the
recoil system is removed together with the lepton. In both cases the recoil system of that event is
slightly altered. This is not a problem for the test, because the imperfection is a property of the
reconstruction, not of the physics: the same procedure is applied to every simulated sample, and it
would be applied in the same way to the data. The reference therefore contains these events with
the same imperfection, and the comparison between data and reference is not affected, provided that
the detector simulation describes the matching correctly.

The preselection then requires a dilepton mass $81<\mll<101\GeV$ and momentum
$20<p_{\ell\ell}<70\GeV$, a recoil mass $120<\mrec<140\GeV$ (computed with the beam-energy spread),
and a recoil system with visible energy $E_{\rm vis}>20\GeV$ and at least two charged tracks. The
first three requirements select $Zh$ events. The last two define the scope of this study: Higgs
decays with a visible final state, that is, with charged particles in the recoil system. Such decays
may also contain photons or invisible particles, as several of our benchmarks do. Fully invisible
Higgs decays, and decays without charged particles, such as $h\to\gamma\gamma$ or
$h\to aa\to4\gamma$, fail these requirements; they are covered by dedicated searches and are not our
target.

Table~\ref{tab:cutflow} shows how each requirement acts on the samples. For $Zh$ events, the largest
loss comes from the leptons themselves: $80\%$ of the filtered events contain a selected $Z$
candidate. The recoil-mass window then keeps $96\%$ of the remaining events, losing mainly the ISR
tail. In the end, the selected $Zh$ yield is $94\,199$ events, or $64.6\%$ of
$\sigma(Zh)\,\BR(Z\to ee,\mu\mu)\,L$. For the $ZZ$ background, the decisive cuts are those on the
momentum and the recoil mass, and the reason is simple kinematics. In $\ee\to ZZ$ with two on-shell
$Z$ bosons, each $Z$ has a momentum of $78\GeV$, above the upper cut on $p_{\ell\ell}$, and a recoil
mass near $m_Z$, far below the window. The $Z$ boson of $Zh$ production, in contrast, has a momentum
of $52\GeV$. Bhabha events are reduced step by step: the dilepton-mass and recoil-mass windows each
remove more than half of the remaining events, and the momentum window removes another half.

\begin{table*}[t]
	\caption{Cut flow of the SM samples: expected events at $10.8\abinv$ after the generator-level filter
		and after each requirement of the preselection. The $Zh$ numbers include the rate correction of
		$0.9507$. The last row gives the number of simulated events after the full preselection.
		\label{tab:cutflow}}
	\begin{ruledtabular}
		\begin{tabular}{lrrrrrr}
			Requirement & $Zh$ & $ZZ$ & $WW$ & $\gamma^*/Z\to\mu\mu$ & $\gamma^*/Z\to\tau\tau$ & Bhabha \\
			\hline
			Generator filter                  & 138\,940 & 619\,338 & 121\,005 & 17\,927 & 8\,392 & 100\,676 \\
			$Z$ candidate                     & 111\,104 & 498\,185 &   3\,733 & 11\,466 & 2\,811 &  78\,148 \\
			$81<\mll<101\GeV$                 &  99\,521 & 414\,446 &   1\,333 &  6\,708 &    933 &  33\,025 \\
			$20<p_{\ell\ell}<70\GeV$          &  98\,616 & 192\,869 &   1\,104 &  3\,689 &    715 &  16\,619 \\
			$120<\mrec<140\GeV$               &  94\,536 &  65\,283 &      527 &  1\,694 &    358 &   5\,879 \\
			$E_{\rm vis}>20\GeV$              &  94\,351 &  65\,106 &      411 &  1\,562 &    315 &   5\,789 \\
			$\ge2$ charged tracks             &  94\,199 &  64\,676 &      370 &  1\,363 &    310 &   5\,368 \\
			\hline
			Simulated events after selection  & 271\,192 & 127\,402 & 367 & 17\,482 & 355 & 8\,526 \\
		\end{tabular}
	\end{ruledtabular}
\end{table*}

\subsection{Background composition}
\label{sec:composition}
After the preselection, the SM sample comprises $166\,286$ expected events at $10.8\abinv$: $Zh$
$94\,199$, $ZZ$ $64\,676$, Bhabha $5\,368$, $\gamma^*/Z\to\mu\mu$ $1\,363$, $WW$ $370$ and
$\gamma^*/Z\to\tau\tau$ $310$. The SM Higgs decays thus make up $57\%$ of the sample, and $ZZ$
events make up most of the rest. The other backgrounds together amount to only a few per cent.

These small backgrounds would hardly matter if they were spread evenly, but they are not. They
gather in the region of small visible mass $m_{\rm vis}$ of the recoil system, where SM Higgs decays
are rare. Table~\ref{tab:composition} shows this clearly. Below $m_{\rm vis}=10\GeV$ the two-fermion
backgrounds, Bhabha and $\ell\ell$, make up $81\%$ of the SM. This is exactly the region populated by
exotic decays with invisible particles, such as B6 and B5 with $r_{\rm inv}>0$
(Sec.~\ref{sec:benchmarks}). A dedicated search could simply remove this region with a cut; a
signal-agnostic search cannot, without losing precisely these signals. We therefore keep in the
reference every background that exceeds $1\%$ of the SM in any bin of $m_{\rm vis}$. All five
processes pass this criterion.

\begin{table}[t]
	\caption{Composition of the preselected SM sample in bins of the visible mass of the recoil system:
		percentage of the SM in each bin, and the total number of expected events at $10.8\abinv$.
		$\ell\ell$ denotes $\gamma^*/Z\to\mu\mu,\tau\tau$.\label{tab:composition}}
	\begin{ruledtabular}
		\begin{tabular}{lrrrrrr}
			$m_{\rm vis}$ [GeV] & $<10$ & 10--30 & 30--60 & 60--90 & 90--110 & $>110$ \\
			\hline
			$Zh$       &  8.3 & 42.4 & 57.6 & 41.1 & 41.5 & 68.5 \\
			$ZZ$       &  6.3 & 40.3 & 33.2 & 57.2 & 58.0 & 28.4 \\
			$WW$       &  4.3 &  1.5 &  1.2 &  0.2 &  0.1 &  0.0 \\
			$\ell\ell$ & 24.9 &  6.6 &  2.8 &  0.6 &  0.1 &  0.2 \\
			Bhabha     & 56.3 &  9.2 &  5.2 &  1.0 &  0.3 &  2.8 \\
			\hline
			events     & 2835 & 5111 & 8123 & 21385 & 36741 & 92092 \\
		\end{tabular}
	\end{ruledtabular}
\end{table}

\paragraph*{Two-fermion backgrounds.} Since the two-fermion backgrounds dominate this region, it is
worth explaining how such an event passes the selection at all. An $\ee\to\ee$ or $\mu\mu$ event with
photons has no charged particle in its recoil system, so at first sight it should fail the
requirement of two charged tracks. It can pass only if a photon of the event splits into a charged
pair, $\gamma\to f\bar f$ with $f=e,\mu,\tau,q$, in the QED shower. That this is indeed the mechanism
can be checked directly: with these splittings switched off, no event of either sample passes the
generator filter.

The selected events are therefore $\ee\to\ell\ell\gamma^*$ events, in which a radiated photon has
split into a low-mass pair, $\gamma^*\to f\bar f$. The pairs are light: their median mass is
$0.2$--$0.4\GeV$, about two thirds of them are below $1\GeV$, and none is above $10\GeV$. The photon
that splits is an ISR photon in $95\%$ of the selected Bhabha events, and a final-state photon in
$87\%$ of the selected $\mu\mu$ events. A light pair alone, however, cannot give the event a recoil
mass near $125\GeV$. That recoil mass comes from hard ISR photons, which carry away a large part of
the collision energy and mostly escape along the beam pipe, so that the lepton pair recoils against
them much as the $Z$ boson recoils against the Higgs boson in a $Zh$ event. The pair can also take
part in the $Z$ candidate itself: in $44\%$ of the selected Bhabha events, one of the two leptons of
the $Z$ candidate comes from the pair, and only the other from the hard scattering.

Two consequences follow for the simulation. The first concerns the boundary between two samples.
\textsc{Pythia} allows a photon in the shower to split only into pairs lighter than $10\GeV$
(\texttt{TimeShower:mMaxGamma}). Heavier virtual photons are instead described by the matrix element
of the $ZZ$ sample, which starts exactly at $m_{\gamma^*}=10\GeV$. The two descriptions therefore
meet at the same mass, with neither a gap nor an overlap between them. The second consequence
concerns the rate. Because the pairs are produced by the shower, how often they occur depends on the
scale at which the shower starts. We treat this dependence as an uncertainty in
Sec.~\ref{sec:twofermion}.

\paragraph*{Processes checked and neglected.} Finally, we checked whether any process outside our
samples could enter the selection. Three candidates come to mind: $e^\pm\gamma\to e^\pm Z$ and
$\gamma\gamma\to\ell\ell$, in the equivalent-photon approximation~\cite{Budnev:1975poe}, and
$\ee\to\nu_e\bar\nu_e Z$ through $W$ exchange. 

None of them survives the preselection. In the photon-induced processes, apart from the two leptons
of the $Z$ candidate, an event contains only the spectator electrons, which are lost in the beam
pipe, and at most one further electron. Its recoil system therefore has fewer than two charged
tracks, and the event fails the preselection. We confirmed this with samples generated with MG5\_aMC~\cite{Alwall:2014hca} and its
leading-logarithmic lepton PDFs~\cite{Frixione:2021zdp}: no event of any of the three processes
passes the selection. We also neglect the interference between the four-fermion final states of
the $ZZ$, $WW$ and $\gamma^*/Z$ samples.

With this, the SM sample is fully defined: we know which events it contains, how they are simulated
and which processes contribute where. The next section describes how we compare this sample with the
data without assuming what a signal looks like.
\section{Signal-agnostic test}
\label{sec:method}

With the SM sample defined, we can now ask how to tell whether the data agree with it, without
saying in advance what a disagreement would look like. This section builds the test that answers
that question. We begin with the idea behind it, a classifier that compares the data with the SM
reference, and explain why such a classifier is sensitive to any signal. We then describe the
reference and the features the classifier sees, and finally the procedure that turns its output into
a calibrated significance. All settings described here were fixed before the benchmarks of
Sec.~\ref{sec:benchmarks} were analysed.

\subsection{Classifier as a likelihood-ratio estimator}
Let $x$ denote the features of the recoil system of an event, and suppose that we have two samples:
a data sample drawn from $p_{\rm data}(x)$, and a reference sample drawn from the SM prediction
$p_{\rm ref}(x)$. A classifier $f(x)$ trained with binary cross-entropy to separate the data
(label 1) from the reference (label 0) then approximates
\begin{equation}
	\frac{f(x)}{1-f(x)}\;\propto\;\frac{p_{\rm data}(x)}{p_{\rm ref}(x)} .
\end{equation}

The meaning of this relation is simple, and it is the key to the whole method. If the data contain
only SM events, then $p_{\rm data}=p_{\rm ref}$, and the classifier output carries no information:
there is nothing to learn. If instead the data contain a small admixture of new physics,
$p_{\rm data}=(1-\epsilon)\,p_{\rm ref}+\epsilon\,p_S$, the ratio rises wherever the signal sits.
The classifier therefore learns where the signal is, although it is never shown a signal label. This
is the principle of classification without labels~\cite{Metodiev:2017vrx}. The same idea, a
classifier that estimates the ratio of the data to a reference, underlies goodness-of-fit tests for
new physics~\cite{DAgnolo:2018cun,Grosso:2023scl}.

It follows that the method does not search for a particular signal. It searches for any region of the
feature space where the data have more events than the reference predicts. This generality has a
price: the method responds in the same way to any deficiency of the reference, since a mismodelled
reference also produces regions with more data than predicted. We study this point at length in
Sec.~\ref{sec:systematics}.

\subsection{SM reference}
\label{sec:reference}
Because the test is only as good as the reference it compares with, we first state what the reference
is. It is the full simulation of Sec.~\ref{sec:samples}: SM $Zh$ and all backgrounds, normalised to
the expected yields at $10.8\abinv$. A simulated reference is unavoidable here. The SM Higgs decays
populate only the signal region of the recoil mass, so their distribution cannot be taken from
sidebands, whatever method is used.

This choice places the burden on the quality of the simulation, and we address it in two ways.
First, we include the uncertainty of the parton shower in the test itself
(Sec.~\ref{sec:modelling}). Second, we measure how large a mismodelling the test tolerates: for the shower, the generator, the
detector and the beam (Secs.~\ref{sec:tolerance}--\ref{sec:bes}). In a real analysis,
the simulation would, in addition, be validated in control regions, for example with
$ZZ\to\ell\ell q\bar q$ at $\mrec\simeq m_Z$, and with the FCC-ee $Z$-pole data.

\subsection{Features}
\label{sec:features}
The next question is what the classifier is allowed to see. Only properties of the recoil system
enter the test. The kinematics of the $Z$ candidate are the same for the SM Higgs decays and for any
exotic decay, so they carry no information about the decay and are not used. Nor is any simulation
truth used. In particular, the random beam-energy shift of Sec.~\ref{sec:samples}, and the recoil
mass computed without it, are excluded by the code, so the classifier cannot learn from quantities
that real data would not provide.

The features fall into two groups. The first group, which we call ``base'', contains 14 event-level
features: the recoil mass $\mrec$; the visible energy, momentum, mass and polar angle of the recoil
system; its numbers of charged particles, photons, neutral hadrons and particle-flow candidates; the
missing energy, momentum, polar angle and mass squared (computed with the beam-energy spread); and
the number of additional isolated leptons. These features describe the recoil system as a whole, but
not how its energy is distributed among its constituents.

That is the role of the second group, which contains 21 features that describe the structure of the
decay. They are computed in the rest frame of the recoil system, which for $Zh$ events is the rest
frame of the Higgs boson, and they are of four kinds, each sensitive to a different property of the
decay.

The first kind describes the jets. We cluster the recoil system with the Durham
algorithm~\cite{Catani:1991hj}, as implemented in \textsc{FastJet}~\cite{Cacciari:2011ma}, in its
exclusive mode, in which the particles are merged until a chosen number of jets remains. Three
features come from the clustering sequence itself. The jet resolutions $\ln y_{23}$, $\ln y_{34}$ and
$\ln y_{45}$ are the values of the Durham distance at which the event changes from three to two, from
four to three and from five to four jets; they measure how many hard partons the decay contains. The
remaining features come from clustering into a fixed number of jets. With exactly two jets, we use
the masses of the two jets. With exactly four jets, we pair the jets into the two dijets whose masses
are most nearly equal, and describe this pairing by the mean mass of the two dijets and their
relative asymmetry $|m_1-m_2|/(m_1+m_2)$; we add the smallest dijet mass and the largest single-jet
mass. A decay through two particles of equal mass, each decaying into two jets, gives a small
asymmetry and a mean dijet mass near the mass of those particles. These features are therefore
sensitive to intermediate states that decay into pairs of jets.

The second kind describes the overall shape of the decay. From the momentum tensor
$S^{\alpha\beta}=\sum_i p_i^\alpha p_i^\beta/\sum_i|\vec p_i|^2$, summed over the particles of the
recoil system, with eigenvalues $\lambda_1\ge\lambda_2\ge\lambda_3$ and $\sum_k\lambda_k=1$, we take
the sphericity $\tfrac32(\lambda_2+\lambda_3)$ and the aplanarity $\tfrac32\lambda_3$. From the
linearised tensor
$\Theta^{\alpha\beta}=\sum_i p_i^\alpha p_i^\beta/|\vec p_i|\,\big/\sum_i|\vec p_i|$, with
eigenvalues $\mu_1,\mu_2,\mu_3$, we take the $C$ and $D$ parameters,
$C=3(\mu_1\mu_2+\mu_1\mu_3+\mu_2\mu_3)$ and $D=27\,\mu_1\mu_2\mu_3$. All four vanish for a
back-to-back two-body decay and grow as the energy is spread over more directions; $D$ and the
aplanarity are non-zero only when the decay is not confined to a plane.

The third kind is a lifetime tag, built from the impact parameters of the tracks. For each track we
form the significance $S_{\rm IP}=[(d_0/\sigma_{d_0})^2+(z_0/\sigma_{z_0})^2]^{1/2}$, count the tracks
with $S_{\rm IP}>3$ and with $S_{\rm IP}>5$, compute $\ln(1+S_{\rm IP}^{\max})$, and count how many of
the four Durham jets contain at least two tracks with $S_{\rm IP}>3$. These features respond to $b$
and $c$ hadrons and to $\tau$ leptons. The fourth kind describes isolated photons, defined as photons
with $E>5\GeV$ and less than $20\%$ additional energy within $0.3\,$rad: their number, the energies of
the two leading ones and their invariant mass.

When an event has too few particles for a given clustering, the corresponding features are set to a
fixed value outside their physical range. The classifier can then recognise such events as a
separate class, instead of confusing them with events that have genuine values.

Together, these four kinds of features are sensitive to the number and masses of intermediate states,
to the shape of the decay, to long-lived particles and to photons, which are the properties in which
exotic decays most often differ from the SM. The union of both groups, 35 features in all, is our
default. We use the base group alone only to show what the decay-structure features add
(Sec.~\ref{sec:sensitivity}).

\subsection{Classifier and pseudo-experiments}
\label{sec:test}
For the classifier itself, we use a gradient-boosted decision-tree ensemble,
\textsc{XGBoost}~\cite{Chen:2016btl}. We chose it because it is robust on tabular features of mixed
type and needs little tuning. Its settings are listed in App.~\ref{app:settings}.

To learn how the test behaves, with and without a signal, we evaluate it with pseudo-experiments.
Each pseudo-experiment proceeds in four steps.

First, every simulated sample is divided at random into four quarters: two for the pseudo-data
(training and test) and two for the reference (training and test). The division is drawn anew in
every pseudo-experiment, because some samples are small. If one division were kept for all
pseudo-experiments, the particular statistical fluctuations of that division in the small $WW$ and
$\gamma^*/Z$ samples would affect every pseudo-experiment in the same way. In a test in which we did
keep the division fixed, they shifted the mean of the test statistic without signal by $+0.6$.

Second, the pseudo-data are drawn from the two data quarters, with replacement and with
Poisson-fluctuated yields. Each of the two halves, training and test, corresponds to half of the
$10.8\abinv$. A signal at branching ratio $\BR$ replaces a fraction $\BR$ of the SM $Zh$ events, as
an exotic decay would, since every exotic decay is a Higgs decay that would otherwise have been an SM
one.

Third, the classifier is trained on the two training quarters: the pseudo-data with label 1, and the
reference with label 0, weighted to the same total. It is then applied only to the two test
quarters, so that no event is scored by a classifier that has seen it. As a consequence, the count of
the next step uses half of the data. With real data, the data would be divided into two halves in the
same way. We compared this scheme with a five-fold cross-training, which uses all events for the
count. In early tests it gave the same sensitivity, but a distribution without signal with heavier
tails, so we kept the simpler scheme.

Fourth, we place two thresholds on the classifier score, at the top $1\%$ and the top $0.1\%$ of the
weighted reference, and count the pseudo-data events above each. If the classifier has learned a
signal, these events are where it will show up.

\subsection{Test statistic}
The counts above the thresholds must now be compared with what the reference predicts. For each
threshold, let $n$ be the number of pseudo-data events above it and $\lambda$ the number expected
from the reference. We define
\begin{equation}
	Z=\frac{n-\lambda}{\sqrt{\lambda+\sigma_\lambda^2+\sigma_{\rm pool}^2+\sigma_{\rm mod}^2}} .
	\label{eq:Z}
\end{equation}
The four terms in the denominator have distinct origins. The first is the Poisson fluctuation of the
data. The second, $\sigma_\lambda$, is the Monte Carlo uncertainty of $\lambda$.  The third, $\sigma_{\rm pool}^2=\sum_k(\mu_k/M_k)^2\,m_k$, arises because the pseudo-data are drawn
with replacement from finite pools of simulated events: $\mu_k$ events of process $k$ are drawn from a
pool of $M_k$ events, of which $m_k$ lie above the threshold. The number $m_k$ fluctuates from one
division of the samples to the next, and this adds to the count $n$ a variance that real data, drawn
fresh by nature, would not have. The term therefore exists only for pseudo-data and vanishes for real
data. Without it, the spread of the test statistic without signal would be overestimated by about
$20\%$. The fourth term,
$\sigma_{\rm mod}$, is the modelling uncertainty of Sec.~\ref{sec:modelling}.

We do not know in advance which threshold suits a given signal, so the test statistic uses both. It
is the larger of the two values, $T=\max(Z_{1\%},Z_{0.1\%})$. The two thresholds serve signals of
different purity: the top $1\%$ collects a broad excess, the top $0.1\%$ a small but very pure one.
Taking the maximum makes the choice between them part of the statistic, and its look-elsewhere effect
is therefore included in the calibration below. App.~\ref{app:thresholds} shows that looser or
tighter thresholds change the reach by less than about $15\%$ for all benchmarks but one.

\subsection{Calibration}
\label{sec:calibration}
A value of $T$ means little until we know how often it occurs without a signal. We obtain this
distribution, the ``null'' distribution, from 1000 pseudo-experiments. A significance of $3\sigma$ or
$5\sigma$, however, lies in the far tail of this distribution, beyond the reach of 1000
pseudo-experiments, so we need a model of the tail.

The model follows from the construction of $T$. Under the null, each of the two $Z$ values is close to
Gaussian, and the two are correlated, because the top $0.1\%$ is a subset of the top $1\%$. We
therefore describe $(Z_{1\%},Z_{0.1\%})$ by a bivariate Gaussian, with means, standard deviations and
correlation taken from the null pseudo-experiments of the same setting. Since $T$ is below $t$ only when both values are below $t$, the
$p$-value of an observed $T=t$ is
\begin{equation}
	p(t)=1-\Phi_2(t,t;\boldsymbol\mu,\Sigma),
	\qquad Z_{\rm cal}(t)=\Phi^{-1}\!\big(1-p(t)\big),
	\label{eq:calibration}
\end{equation}
with $\Phi_2$ the bivariate Gaussian cumulative distribution. Every significance quoted in this paper
is this $Z_{\rm cal}$, unless stated otherwise. We check the model against the empirical distribution
of the null pseudo-experiments in Sec.~\ref{sec:nullresults}.

With the calibration in place, the sensitivity to a signal follows directly. A signal at a given
$\BR$ is characterised by the median of $T$ over 20 pseudo-experiments, converted with
Eq.~\eqref{eq:calibration}. We quote the median because it describes a typical experiment. Each
signal is evaluated at ten values of the branching ratio, from $10^{-3}$ to $3\times10^{-2}$. The
$3\sigma$ ($5\sigma$) reach is the branching ratio at which the median reaches $Z_{\rm cal}=3$ (5),
interpolated linearly in $\ln\BR$ between the two neighbouring points.

All choices above, together with the modelling uncertainty of Sec.~\ref{sec:modelling}, define what
we call the frozen method. Variations of the method are studied in Sec.~\ref{sec:variations}; they
do not enter the main results. What remains is to choose the signals with which to measure the
sensitivity of the frozen method, and the next section introduces them.
\section{Benchmark signals}
\label{sec:benchmarks}

A signal-agnostic test has no target signal, but to measure how sensitive it is, we still need
signals to test it on. These benchmark signals play a different role from the signal of a dedicated
search: they are used only to \emph{evaluate} the method, never to train or tune it, and they were
fixed before the method was frozen. What matters is therefore not how well motivated any single
benchmark is, but how different the benchmarks are from each other. Decays of the Higgs boson into
pairs of light scalars, into hidden-valley sectors and into invisible states are among the
best-motivated exotic decays~\cite{Curtin:2013fra,Cepeda:2021rql,Strassler:2006im}, and within these
classes we chose six families of decays that span different topologies rather than different masses
of one topology: $b$ quarks, gluons, $\tau$ leptons, photons, a high-multiplicity dark shower, and
missing energy. With several mass points per family, there are sixteen benchmark points in all
(Table~\ref{tab:benchmarks}). This section describes how each of them is simulated and normalised,
and how many events it contributes.

\begin{table}[h]
	\caption{Benchmark exotic Higgs decays. B1--B4: $m_a=15$, 30 and $50\GeV$; B5: $r_{\rm inv}=0$ and
		0.3; B6: $\Delta m=m_{\chi_2}-m_{\chi_1}=10$ and $40\GeV$.\label{tab:benchmarks}}
	\small
	\begin{ruledtabular}
		\begin{tabular}{lll}
			& Decay & Feature tested \\
			\hline
			B1 & $h\to aa\to b\bar b b\bar b$ & $b$ jets, equal-mass pairs \\
			B2 & $h\to aa\to b\bar b\,\tau^+\tau^-$ & mixed, neutrinos \\
			B3 & $h\to aa\to gggg$ & no $b$ jets, SM-like \\
			B4 & $h\to aa\to \gamma\gamma\, gg$ & isolated photons \\
			B5 & Higgs-portal dark shower & high multiplicity, soft \\
			B6 & $h\to\chi_2\chi_1$, $\chi_2\to\chi_1 q\bar q$ & jets, missing energy \\
		\end{tabular}
	\end{ruledtabular}
\end{table}

\paragraph*{The Higgs boson in the signal samples.} The benchmarks are generated with the same
\textsc{Pythia}~8.312 setup and detector simulation as the SM samples (Sec.~\ref{sec:samples}), so
that signal and background differ only in the Higgs decay. One technical obstacle had to be overcome
first. In \textsc{Pythia}'s SM mode the Higgs boson has hard-coded partial widths for the SM channels
only, so its decay table cannot be forced to exotic final states. We therefore use the second CP-even
scalar of \textsc{Pythia}'s two-Higgs-doublet framework, $H^0$, as a container for the 125\,GeV
Higgs boson. It has $m_{H^0}=125\GeV$, an SM-like $H^0ZZ$ coupling, and a total width fixed at
$4.07\,$MeV, close to the SM value of about
$4.1\,$MeV~\cite{LHCHiggsCrossSectionWorkingGroup:2016ypw}. The width is far below the experimental
resolution, so its precise value plays no role. The $H^0$ is produced in $\ee\to H^0Z$ through
$s$-channel $Z$ exchange, like the SM Higgs boson.

Since the container is a different particle in the generator, we checked that it is produced exactly
like the SM Higgs boson. At generator level, with ISR, the $H^0Z$ and SM $Zh$ samples have the same
$Z$ kinematics. The means of $p_{\ell\ell}$ and $\mrec$ agree within $0.1\%$, and
Kolmogorov--Smirnov tests of $p_{\ell\ell}$, $\cos\theta_Z$ and $\mrec$ give $p$-values of $0.87$,
$0.27$ and $0.57$, for two samples of 20\,000 events. The $Z$ side of a signal event is therefore
indistinguishable from that of an SM $Zh$ event, as it should be.

\paragraph*{Normalisation.} The container also simplifies the normalisation. Each benchmark is
generated with $\BR(h\to X)=1$, the exotic channel carrying the full width, so that one sample serves
every branching ratio. The produced $Z$ boson is forced to decay into $ee$ or $\mu\mu$. Unlike in the
SM sample, this loses no decay channel, because the exotic decays contain no $Z$ boson. The cross
section of \textsc{Pythia}'s $H^0Z$ process is not used. Instead, the signal yield is
\begin{equation}
	N_S=\BR(h\to X)\;\sigma(Zh)\,\BR(Z\to ee,\mu\mu)\;L\;\epsilon_X ,
\end{equation}

with $\sigma(Zh)$ taken from the SM sample, $\BR(Z\to ee,\mu\mu)$ from the branching-ratio table of
\textsc{Pythia}, and $\epsilon_X$ the efficiency of the generator filter and the preselection for the
benchmark sample. Because this normalisation does not rely on the generated $Z$ decays, the rate correction of
Sec.~\ref{sec:smsamples} is not needed for the benchmarks. For a given branching ratio, the
pseudo-data then contain $(1-\BR)$ of the SM $Zh$ events and $\BR$ of the benchmark events. The
exotic decays thus replace part of the SM Higgs decays, as they would in nature.

We now describe the six families in turn, beginning with the decays through a light pseudoscalar.

\paragraph*{B1--B4.} In the first four families the Higgs boson decays into a pair of light
pseudoscalars, $h\to aa$. The pseudoscalar $a$ is a narrow ($\Gamma_a=1\,$MeV), promptly decaying
spin-0 state with $m_a=15$, $30$ and $50\GeV$. The families differ only in how $a$ decays, and hence
in which feature of the decay they test. In B1 it decays into $b\bar b$, giving four $b$ jets that
form two pairs of equal mass, and the branching ratio of the benchmark is
$\BR(h\to aa\to b\bar bb\bar b)$. B3 replaces the $b$ quarks by gluons, $a\to gg$, with branching
ratio $\BR(h\to aa\to gggg)$; with no $b$ jets and no displaced tracks, this is the benchmark that
most resembles the SM Higgs decays. In B2 each pseudoscalar decays into $b$ quarks or $\tau$ leptons
with $\BR(a\to b\bar b)=\BR(a\to\tau^+\tau^-)=0.5$, so that the final states are $b\bar b\tau\tau$
($50\%$), $4b$ and $4\tau$ ($25\%$ each), and the neutrinos of the $\tau$ decays carry away part of
the energy. The branching ratio of B2 is that of the whole mixture, $\BR(h\to aa)$ with this fixed
composition; the $b\bar b\tau\tau$ final state alone accounts for half of it.

B4 adds photons. It is the pure $\gamma\gamma gg$ final state, with one $a\to\gamma\gamma$ and one
$a\to gg$, and its branching ratio is $\BR(h\to aa\to\gamma\gamma gg)$. For a realistic pseudoscalar
with $\BR(a\to\gamma\gamma)\ll1$, this is the dominant final state with photons, and its branching
ratio equals $\BR(h\to aa)\times2\BR(a\to\gamma\gamma)\BR(a\to gg)$; our results apply to this
product, whatever its factors. Simulating the final state requires one more step, because the two
$a$'s of one event cannot be given different decays in \textsc{Pythia}. The second $a$ is therefore
represented by a second spin-0 state with identical mass and width, and in the generation the two
states decay exclusively into $\gamma\gamma$ and into $gg$, respectively. Since spin-0 states decay
isotropically, no spin correlations are lost.

\paragraph*{B5.} The fifth family is of a different kind. Instead of a few hard partons, the Higgs
boson produces a shower of dark hadrons. We simulate this Higgs-portal dark shower with the Hidden
Valley module of \textsc{Pythia}~\cite{Carloni:2010tw,Carloni:2011kk}. The Higgs boson decays into a
pair of dark quarks, $h\to q_v\bar q_v$, which shower and hadronise in a confining SU(3) dark sector
with one dark flavour. The dark coupling runs with $\Lambda_{\rm HV}=10\GeV$, and the dark shower
stops at $p_{T,\min}=11\GeV$. The dark hadrons are dark pions $\pi_d$ of $15\GeV$ and dark rho
mesons $\rho_d$ of $20\GeV$; the dark-quark constituent mass of $9.375\GeV$ follows from
$2m_{q_v}=(3m_{\rho_d}+m_{\pi_d})/4$. Both masses were chosen with the decays in mind. With
$m_{\pi_d}=15\GeV$, the decay $\pi_d\to b\bar b$ can hadronise into two $B$ mesons, and with
$m_{\rho_d}<2m_{\pi_d}$ the decay $\rho_d\to\pi_d\pi_d$ is closed.

The dark mesons then decay back into SM particles, promptly and with \textsc{Pythia}'s default
tables. The $\pi_d$ decays proportionally to $m_f^2$, mostly into $b\bar b$, and the $\rho_d$ like an
off-shell photon, including into $e^+e^-$, $\mu^+\mu^-$ and $\tau^+\tau^-$; the $\tau$ leptons from
these decays are treated as unpolarised. A fraction $r_{\rm inv}$ of the dark mesons decays instead
into a pair of stable invisible scalars of $1\GeV$. We use $r_{\rm inv}=0$ and $0.3$; the measured
fraction for the second point is $0.306\pm0.008$. With these parameters an event typically contains
four dark mesons, so the final state is a high-multiplicity spray of soft particles rather than a
few well-separated jets.

\paragraph*{B6.} The last family tests the opposite extreme, a decay in which most of the energy is
invisible. The Higgs boson decays into two neutral fermions, $h\to\chi_2\chi_1$, where $\chi_1$ is
stable and invisible with a mass of $20\GeV$. The mass difference is $m_{\chi_2}-m_{\chi_1}=40\GeV$
(open) or $10\GeV$ (compressed). The heavier state decays as $\chi_2\to\chi_1q\bar q$, by three-body
phase space without a matrix element, with a quark composition like that of an off-shell $Z$ boson: each down-type quark ($d$, $s$, $b$) is
produced with a relative weight of $0.22$ and each up-type quark ($u$, $c$) with $0.17$. The compressed point has no $b\bar b$ final state, since a $b\bar b$ pair of
less than $10\GeV$ cannot form two $B$ mesons. The benchmark is generic: no supersymmetric model is
assumed, although the topology resembles a neutralino decay. At generator level the invisible
particles carry $68\%$ (open) and $84\%$ (compressed) of the energy of the Higgs decay.

\paragraph*{Validation and detector simulation.} Before production, every benchmark was checked at
generator level: its decay chains, its masses and its invisible fractions. The invisible particles
of B5 and B6 are treated as invisible by the detector simulation and by the generator filter
(Sec.~\ref{sec:generation}). All new states decay promptly. Signatures with displaced vertices,
which dedicated searches target~\cite{Ripellino:2024iem,Gallen:2026vko}, are therefore not
considered here.

\paragraph*{Production and yields.} For each benchmark point, $20\,000$ accepted events are passed
through the full chain of the generator filter, \textsc{Delphes} and preselection. The generator filter
accepts $91$--$93\%$ of the generated events, and $82\%$ for the compressed B6 point. Together with
the preselection, the selection keeps $62.5$--$70.6\%$ of the produced signal events, close to the
$64.6\%$ of SM $Zh$. This is what one expects from a recoil tag: the selection acts mainly on the
$Z$ boson, which is the same for all decays. The exception is again the compressed B6 point, with
$38.8\%$. Most of its energy is invisible, so its visible energy often falls below the cut
$E_{\rm vis}>20\GeV$. We keep this cut, which is part of the definition of the visible final states
studied here (Sec.~\ref{sec:selection}), rather than adapt it to one benchmark.

These efficiencies translate into very small signals. At $\BR=10^{-3}$ a benchmark contributes
between $91$ and $103$ events to the $1.66\times10^5$ events of the SM, and the compressed B6 point
$57$. Only half of these events, between $45$ and $52$ (and $28$ for the compressed B6 point), enter the
training of the classifier. These numbers set the scale of the problem. A signal at the per-mille
level is a few tens of events in the training sample, spread over 35 features, and the classifier
must find them without being told where to look.

The benchmarks differ not only in their topology but also in where they sit relative to the
backgrounds. B5 with $r_{\rm inv}>0$ and both B6 points put a large part of the signal at small
visible mass and large missing energy. This is the region dominated by the two-fermion and $WW$
backgrounds (Sec.~\ref{sec:composition}), and it is the reason why these backgrounds must be part of
the reference. The other benchmarks sit among the SM Higgs and $ZZ$ events at larger visible mass.

With the samples, the method, and the benchmarks in place, we can now measure how well the test
performs, and we turn to the results.
\section{Results}
\label{sec:results}

We now apply the frozen method to the benchmarks. Before any signal is injected, however, the test
must pass a more basic check: without a signal, it must report no signal, and the significances it
quotes must mean what they say. We therefore begin with the distribution of the test statistic
without signal. We then ask whether the benchmark signals can be separated from the SM at all, and
how much of this separation the signal-agnostic test recovers. Finally, we vary the method and the
luminosity to learn what limits the reach. Throughout this section the reference is the nominal
simulation, with the parton-shower uncertainty included; what happens when the simulation itself is
wrong is the subject of Sec.~\ref{sec:systematics}.

\subsection{The null distribution}
\label{sec:nullresults}
\begin{figure}[t]
	\centering
	\includegraphics[width=\columnwidth]{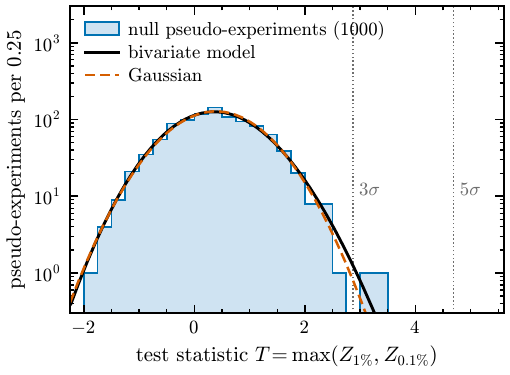}
	\caption{Distribution of the test statistic $T=\max(Z_{1\%},Z_{0.1\%})$ in 1000 pseudo-experiments
		without signal (frozen method). The solid curve is the bivariate model used for the calibration,
		the dashed curve a Gaussian with the same mean and standard deviation. The dotted vertical lines
		mark the values of $T$ that correspond to $3\sigma$ and $5\sigma$ in the bivariate model.\label{fig:null}}
\end{figure}

Figure~\ref{fig:null} shows the distribution of the test statistic $T$ in 1000 pseudo-experiments
without signal. Its mean is $+0.39$ and its standard deviation is $0.78$; the largest of the 1000 values
is $3.43$. A positive mean may seem surprising for a test without signal, but it follows from the
definition of $T$ as the larger of two values. Each of the two has a mean close to zero, $-0.029$ for
the top $1\%$ and $-0.051$ for the top $0.1\%$, and the larger of two such values is positive on
average. Their standard deviations are $0.853$ and $0.947$, and their correlation is $0.298$.

These five numbers are all that the bivariate model of Eq.~\eqref{eq:calibration} needs, and the
model built from them describes the distribution well. We compare the model with the 1000 values in a
Kolmogorov--Smirnov test. Its statistic $D$ is the largest difference between the cumulative
distribution of the model and that of the pseudo-experiments, and its $p$-value is the probability of
a difference at least as large if the 1000 values were drawn from the model. We find $D=0.016$ and
$p=0.96$, so the pseudo-experiments are fully compatible with the model. The tail, which matters
most for the calibration, also agrees: $0.20\%$ of the pseudo-experiments lie more than three
standard deviations above the mean, compared with $0.13\%$ for a Gaussian. With this model a
$3\sigma$ ($5\sigma$) observation corresponds to $T=2.87$ ($4.69$).

Two further facts about the null matter for what follows. First, the null changes only moderately
between the settings we study: without the modelling uncertainty its mean and standard deviation are
$+0.49$ and $0.90$, and with the 14 base features alone $+0.46$ and $0.90$. Second, and more
important, each setting is always calibrated with its own null. The significances of different
settings can therefore be compared directly, even where their nulls differ.

\subsection{What a classifier can see}
\label{sec:ceiling}
With a calibrated test in hand, one might go straight to the benchmarks. But if the test failed to
find a benchmark, we would not know whether the method had failed or whether the benchmark simply does
not differ from the SM in our features. We therefore first establish what is possible at all. For
this we train a classifier directly on each benchmark against the full SM, with the signal labels
known, and evaluate it on an independent half of the events. It separates every benchmark almost
perfectly. With all 35 features the area under the ROC curve (AUC) is $0.992$--$1.000$: the lowest
values belong to the dark shower B5 ($0.992$--$0.993$) and to B3 at $m_a=50\GeV$ ($0.995$), and all
other points reach at least $0.997$. With the 14 base features alone, the AUC ranges from $0.889$, for
B1 at $m_a=15\GeV$, to $1.000$, for B6. The information is therefore present. The question is how
much of it a test that does not know the signal can use.

\begin{figure*}[t]
	\centering
	\includegraphics[width=\textwidth]{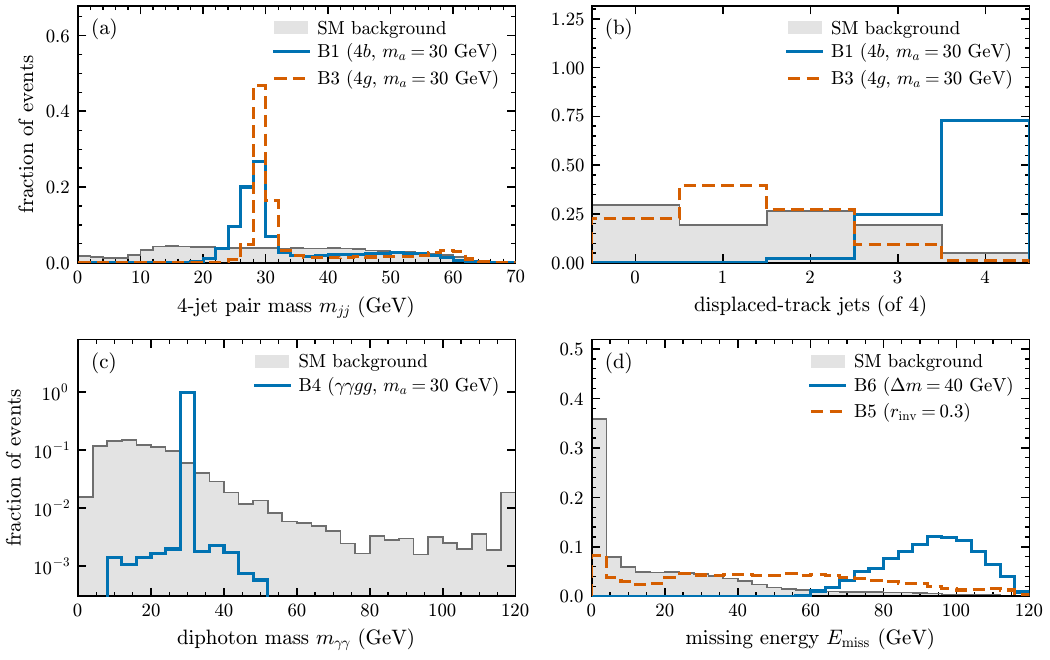}
	\caption{Four decay-structure features for the SM (filled) and for benchmarks (lines), each
		normalised to unit area. (a) Mean dijet mass of the most equal-mass pairing of four Durham jets, for
		events with four jets; B1 and B3 at $m_a=30\GeV$. (b) Number of jets, of four, with at least two
		displaced tracks; same benchmarks, all events. (c) Diphoton mass for events with at least two
		isolated photons, on a logarithmic scale; B4 at $m_a=30\GeV$. (d) Missing energy, all events; B6 at
		$\Delta m=40\GeV$ and B5 at $r_{\rm inv}=0.3$. The last bin of each panel contains the
		overflow.\label{fig:features}}
\end{figure*}

Where this information lies is shown in Fig.~\ref{fig:features}, for four of the decay-structure
features. In panel (a), the two equal-mass dijets of B1 and B3 produce a peak of the mean pair mass
near $m_a$, while the SM distribution is broad. In panel (b), the lifetime tag counts the jets with
displaced tracks. B1 has three or four such jets in almost every event. The SM, whose Higgs decays
are mostly $h\to b\bar b$, spreads over zero to four, and B3 has mostly zero or one. In panel (c),
the diphoton mass of B4 shows a narrow peak at $m_a$ above a falling SM spectrum; only $1.6\%$ of the
SM events have two isolated photons at all. In panel (d), the missing energy of B6 peaks near
$95\GeV$, where the SM has few events, and that of B5 with invisible dark mesons has a long tail.
Each benchmark is thus distinct in at least one feature, but not always in the same one. This is
precisely the situation for which a signal-agnostic test is meant: the classifier must find, for each
signal, the feature in which it stands out, without being told which one it is.

\subsection{Sensitivity of the signal-agnostic test}
\label{sec:sensitivity}
\begin{figure*}[t]
	\centering
	\includegraphics[width=\textwidth]{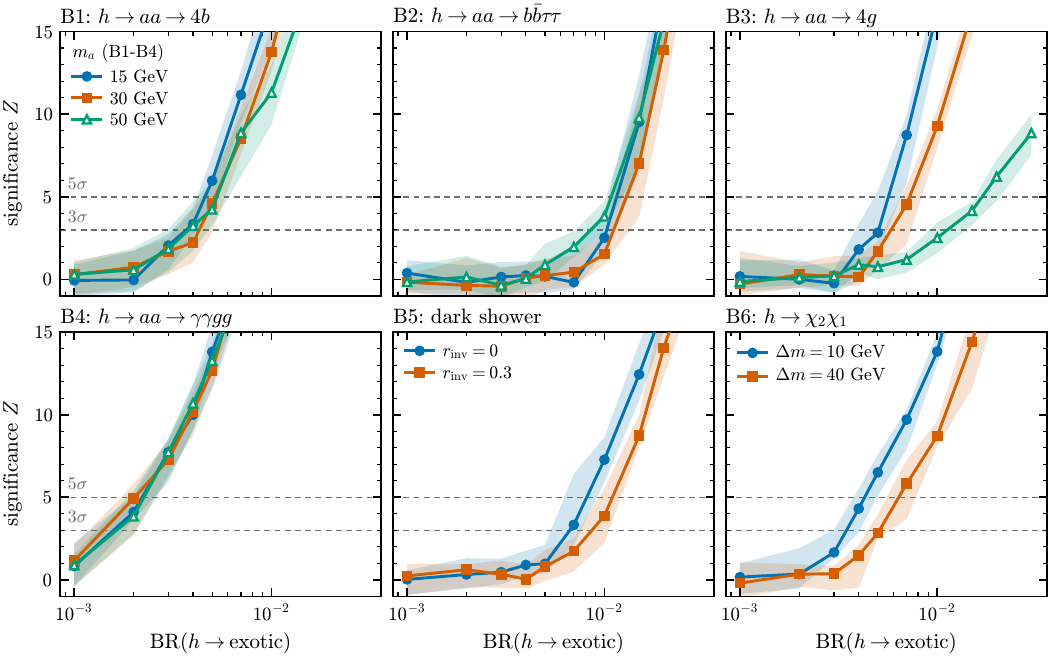}
	\caption{Calibrated significance $Z_{\rm cal}$ of the frozen method versus the exotic branching
		ratio, for the six benchmark families (panels) and their mass or parameter points (one curve
		each). The curves are the median over 20 pseudo-experiments, the bands the 16--84\% range of the
		pseudo-experiments. The horizontal lines mark $3\sigma$ and $5\sigma$.\label{fig:reach}}
\end{figure*}

We now turn to the test itself. Figure~\ref{fig:reach} shows the calibrated significance of the
frozen method as a function of the branching ratio, for all sixteen benchmark points. The curves of
all panels share one shape. The significance stays close to the null level up to a few per mille,
then rises steeply. At $\BR=10^{-3}$ no benchmark reaches $3\sigma$; at $\BR=10^{-2}$ eleven of the
sixteen points are beyond $5\sigma$.

This steep rise has a simple origin. The classifier finds a signal only once the signal events in
the training sample are numerous enough to stand out against the statistical fluctuations of
$10^5$ SM events. Below that point it learns nothing that generalises to the test half; above it,
the selected region quickly becomes pure. We return to this interpretation in the luminosity scan of
Sec.~\ref{sec:lumi}.

\begin{figure}[t]
	\centering
	\includegraphics[width=\columnwidth]{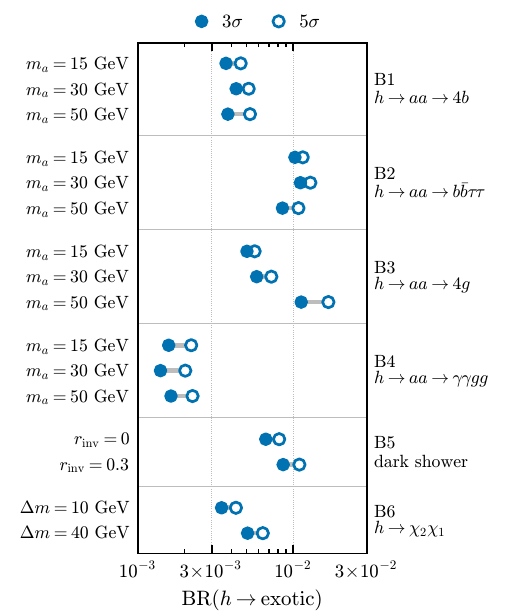}
	\caption{Exotic branching ratio at which the median pseudo-experiment reaches $3\sigma$ (filled
		circles) and $5\sigma$ (open circles) with the frozen method, for the sixteen benchmark
		points.\label{fig:reach_summary}}
\end{figure}

To summarise each curve by one number, Table~\ref{tab:reach} and Fig.~\ref{fig:reach_summary} give
the branching ratios at which the median experiment reaches $3\sigma$ and $5\sigma$. The $3\sigma$
reach ranges from $1.40\times10^{-3}$ for B4 at $m_a=30\GeV$ to $1.13\times10^{-2}$ for B3 at
$m_a=50\GeV$. At the $3\sigma$ point the signal amounts to between $128$ and $1067$ events, i.e.\
$0.08\%$ to $0.64\%$ of the SM sample. The $5\sigma$ reach is higher by a factor of only $1.1$ to
$1.5$, as expected from the steep rise of the significance.

The ordering of the benchmarks follows how distinct they are. B4 is found first: its diphoton peak
puts a small, very pure set of events at the extreme top of the classifier score. B1 and B6 follow,
with displaced tracks and missing energy, respectively. The hardest, with reaches above $8\times10^{-3}$, are B2 at all three masses, the dark shower B5
with $r_{\rm inv}=0.3$, and B3 at $m_a=50\GeV$, and the reasons differ. In B2 the $\tau$ decays
dilute the structure of the event, and we have no $\tau$ identification among the features. In B5
the energy is shared among many soft particles, and part of it is invisible. In B3 at $m_a=50\GeV$
the four-gluon jets resemble the SM $h\to gg$ and $h\to b\bar b$ decays with hard gluon radiation,
the region most affected by the uncertainty of the parton shower.

\begin{table}[t]
	\caption{Branching ratio (in units of $10^{-3}$) at which the median pseudo-experiment reaches
		$3\sigma$ and $5\sigma$. Frozen method: 35 features with the modelling uncertainty. The last two
		columns give the $3\sigma$ reach of the 35 features without the modelling uncertainty and of the 14
		base features alone, each calibrated with its own null; ``--'' means not reached for
		$\BR\le10^{-2}$.\label{tab:reach}}
	\begin{ruledtabular}
		\begin{tabular}{llcccc}
			& & \multicolumn{2}{c}{frozen method} & no $\sigma_{\rm mod}$ & base \\
			\multicolumn{2}{l}{benchmark} & $3\sigma$ & $5\sigma$ & $3\sigma$ & $3\sigma$ \\
			\hline
			B1 & $m_a=15\GeV$ & 3.70 & 4.60 & 3.55 & -- \\
			& $m_a=30\GeV$ & 4.30 & 5.18 & 4.38 & -- \\
			& $m_a=50\GeV$ & 3.81 & 5.28 & 3.42 & -- \\
			B2 & $m_a=15\GeV$ & 10.3 & 11.5 & -- & -- \\
			& $m_a=30\GeV$ & 11.1 & 12.9 & -- & -- \\
			& $m_a=50\GeV$ & 8.54 & 10.8 & 8.40 & -- \\
			B3 & $m_a=15\GeV$ & 5.05 & 5.66 & 5.27 & -- \\
			& $m_a=30\GeV$ & 5.83 & 7.25 & 6.01 & -- \\
			& $m_a=50\GeV$ & 11.3 & 16.9 & 6.85 & 9.75 \\
			B4 & $m_a=15\GeV$ & 1.58 & 2.21 & 1.66 & -- \\
			& $m_a=30\GeV$ & 1.40 & 2.02 & 1.62 & -- \\
			& $m_a=50\GeV$ & 1.64 & 2.25 & 1.51 & -- \\
			B5 & $r_{\rm inv}=0$ & 6.67 & 8.14 & 7.01 & -- \\
			& $r_{\rm inv}=0.3$ & 8.63 & 11.0 & 7.75 & -- \\
			B6 & $\Delta m=10\GeV$ & 3.47 & 4.29 & 3.67 & 3.83 \\
			& $\Delta m=40\GeV$ & 5.09 & 6.38 & 5.08 & 5.45 \\
		\end{tabular}
	\end{ruledtabular}
\end{table}

The two remaining columns of Table~\ref{tab:reach} answer two questions about this reach: what the
decay-structure features contribute, and what the modelling uncertainty costs.

\paragraph*{The role of the decay-structure features.} The last column shows what happens without the
21 decay-structure features. With the 14 base features alone, only three points reach $3\sigma$ below
$\BR=10^{-2}$. Two of them are the B6 points, whose missing energy is an event-level quantity. The
third is B3 at $m_a=50\GeV$, whose gluon jets raise the particle multiplicity. All other benchmarks
need the features that describe how the Higgs boson decayed. This is one of the main results of the
study: for a signal-agnostic search in Higgs decays, the event-level kinematics are not enough.

\paragraph*{The cost of the modelling uncertainty.} The column ``no $\sigma_{\rm mod}$'' shows the
reach without the modelling uncertainty. Fourteen points reach $3\sigma$ in both settings. For
thirteen of them the frozen reach lies between $0.86$ and $1.11$ times the reach without the modelling
term, with a median of $0.99$. The modelling term thus costs almost nothing, which may seem
surprising for an uncertainty that enters the denominator of every $Z$. The reason is that it enters
twice. It lowers the significance of a signal, but it also narrows the null, whose $3\sigma$ point
drops from $T=3.25$ to $2.87$. The two effects nearly cancel.

The exception is B3 at $m_a=50\GeV$, whose reach worsens from $6.85\times10^{-3}$ to
$1.13\times10^{-2}$, by a factor of $1.65$. Its signal populates the same region as a change of the
parton shower, so the uncertainty absorbs part of it. This is the expected behaviour of an honest
test: a signal that looks like a mismodelling of the SM cannot be claimed as new physics with the
same confidence. We show in Sec.~\ref{sec:supervised} that this loss persists even when the signal is
known.

\subsection{Variations of the method}
\label{sec:variations}
The reach quoted so far is that of one particular method, and one may fairly ask whether a
different method would do better. The frozen method makes several choices that could limit its
reach: one classifier per experiment, all features in one classifier, and fixed thresholds. We now
test each of these choices in turn. None of the variations enters the main results. In each
comparison below, a ratio smaller than one means a better reach than that of the frozen method.

\paragraph*{Classifier randomness.} A single trained classifier depends on its random seed, and this
randomness could hide a signal. We therefore replace the single classifier by the average of five
classifiers with different random seeds, with everything else unchanged. Its null has mean $+0.47$
and standard deviation $0.80$ (300 pseudo-experiments). Over the 13 points reached by both, the
ratio of the ensemble reach to the frozen reach has a median of $0.97$ and lies between $0.89$ and
$1.12$. The randomness of the training is therefore not what limits the test.

\paragraph*{Fewer features at a time.} A classifier on 35 features may dilute a signal that shows up
in only a few of them. To see whether this happens, we divide the features into four views, a
partition by physics category: shape (13 features: jet resolutions, jet and dijet masses, event
shapes), flavour (7: lifetime tag and multiplicities), photons (5) and kinematics (10). We then run
the test on each view separately, without the modelling uncertainty, and compare it with the same
test on all features. A signal concentrated in one category is indeed found earlier in that view. The
flavour view reaches $3\sigma$ for B1 at $m_a=15\GeV$ at $\BR=3.45\times10^{-3}$, against
$3.55\times10^{-3}$ with all features, and the shape view reaches $3\sigma$ for B3 at $m_a=15\GeV$ at
$4.10\times10^{-3}$, against $5.27\times10^{-3}$. Other signals, however, need several categories at
once. B6 needs the multiplicity and the missing energy together, and is found only with all
features; B2 is found in no single view. No single view is therefore best for all signals.

\paragraph*{Combining the views.} Choosing the best view after seeing the benchmarks would defeat the
purpose of a signal-agnostic test. We therefore built a test that uses all views at once and lets the
data decide. In this multi-view test, five classifiers are trained on the same pseudo-data: one on
each of the four views and one on all features. Each classifier gives its own statistic $T$. These
five values cannot be compared directly, because each classifier has a null distribution of its own,
so we first standardise each $T$ with the mean and standard deviation of its null. The statistic of
the multi-view test is then the largest of the five standardised values. Taking the largest value is
again a choice made by looking at the data, and its look-elsewhere effect is included by calibrating
the statistic with its own null. Since the statistic is now a maximum over five classifiers rather
than over the two thresholds of a single one, the bivariate model of Sec.~\ref{sec:calibration} does
not apply. We calibrate it instead with a Gaussian with the mean and standard deviation of its null,
$+1.18$ and $0.77$ in 300 pseudo-experiments; the mean is larger than that of the frozen method
because the maximum is now taken over five values instead of two.

The multi-view test reaches $3\sigma$ below $\BR=10^{-2}$ for 14 points. For these, the ratio of its
reach to that of the frozen method has a median of $0.96$ and lies between $0.78$ and $1.09$. The
gain is real for some benchmarks, up to $22\%$ for B1 at $m_a=15\GeV$ and for B4 at $m_a=15$ and
$50\GeV$, but small overall, and it comes at the cost of training five classifiers instead of one.
We therefore keep the simpler frozen method and report the multi-view test as an option.

\paragraph*{A network on the jets.} Engineered features might also miss information that a network
on the event constituents would find. In an exploratory study, we trained a permutation-invariant Deep Sets network~\cite{Komiske:2018cqr} on the four
Durham jets and the base features, with the signal labels known, for five benchmarks. It reached the
same AUC as \textsc{XGBoost} on the same inputs ($0.994$--$0.9996$), while \textsc{XGBoost}
rejected the background better by a factor of $1.2$ to $2.3$. Since a signal-agnostic test depends
on exactly this rejection at the top of the score, we did not pursue a signal-agnostic test with this
network.

\paragraph*{Thresholds.} The last choice is that of the thresholds, which were fixed in advance at the
top $1\%$ and $0.1\%$. We repeat the full test with looser (top $2\%$ and $0.2\%$) and tighter (top
$0.5\%$ and $0.05\%$) thresholds, each with its own null. The median $3\sigma$ reach changes by
factors of $1.04$ and $0.98$. Only B4 responds clearly: its reach worsens by $21$--$29\%$ with the
looser thresholds and improves by $4$--$16\%$ with the tighter ones, because its pure diphoton events
sit at the very top of the score. The details are given in App.~\ref{app:thresholds}. Choosing the
thresholds after seeing the benchmarks would be tuning, so we keep the frozen ones.

Taken together, these variations change the reach by at most about $30\%$ for single benchmarks, and
by a few per cent in the median. The reach of the test is set by the data, not by the details of the
classifier.

\subsection{Dependence on the luminosity}
\label{sec:lumi}
The last statement can be tested directly by changing the amount of data. If the reach were limited
only by statistics, it would scale as $\BR_{3\sigma}\propto L^{-1/2}$. We repeat the frozen method
with the luminosity reduced to $1/8$, $1/4$, $1/2$ and $3/4$ of $10.8\abinv$, each with its own null
of 500 pseudo-experiments. The null hardly changes: its mean lies between $0.40$ and $0.47$ and its
standard deviation between $0.80$ and $0.89$.

\begin{figure}[t]
	\centering
	\includegraphics[width=\columnwidth]{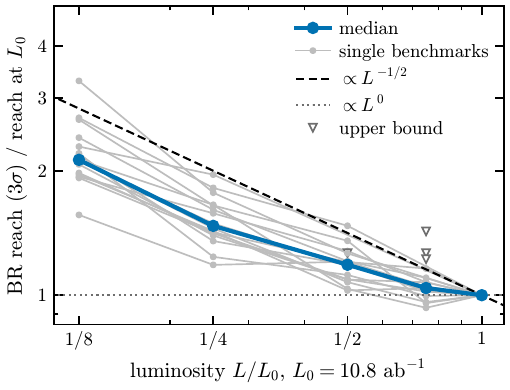}
	\caption{The $3\sigma$ reach in branching ratio versus the integrated luminosity, both relative to
		their values at $L_0=10.8\abinv$, for the frozen method; each luminosity uses its own null. Thin grey
		lines: individual benchmarks; open triangles: upper bounds (reach below the grid); thick line: median.
		The dashed line is the statistical scaling $L^{-1/2}$, the dotted line a reach independent of the
		luminosity.\label{fig:lumi}}
\end{figure}

Figure~\ref{fig:lumi} shows the result. For each benchmark we fit the $3\sigma$ reach with
$\BR_{3\sigma}\propto L^{-\alpha}$, so that $\alpha=1/2$ corresponds to a test limited by statistics
alone and $\alpha=0$ to one limited entirely by uncertainties that do not shrink with the luminosity.
The median exponent over the benchmarks is $\alpha=0.36$, with a range of $0.19$ to $0.57$. The test
thus lies between the two limits: more data help, but less than they would in a purely statistical
analysis, because part of the reach is limited by the modelling and Monte Carlo uncertainties. As an
example, the reach for B1 at $m_a=15\GeV$ weakens from $3.70\times10^{-3}$ at the full luminosity to
$8.08\times10^{-3}$ at one eighth of it, a factor of $2.2$, where the statistical scaling would give
$\sqrt8\approx2.8$. The flattest dependence, $\alpha=0.19$, belongs to B3 at $m_a=50\GeV$, the
benchmark that is limited by the modelling uncertainty, as expected for a systematics-limited case.
For B4 the significance already exceeds $3\sigma$ at the smallest branching ratio of the grid at
three quarters of the luminosity, and for $m_a=15\GeV$ also at one half. These points give only
upper bounds on the reach and are not used in the fits.

In practical terms, at half of the nominal luminosity, as for two detectors instead of four, the
median reach weakens by a factor of about $1.2$.

We have now seen what the test can find when the reference is the nominal simulation. A real
experiment, however, will be compared with a simulation that is not perfect, and the next section asks
how the test behaves when the simulation is wrong.
\section{Robustness against mismodelling}
\label{sec:systematics}

Throughout this paper the reference is a simulation, and the test compares the data with it. An
anomaly detector reports any difference between the two, and a difference caused by an imperfect
simulation looks to it exactly like new physics. With about $10^5$ recoil-tagged Higgs decays, even a
small deficiency of the simulation could therefore produce a false signal. This section asks how
large such deficiencies may be before the test is fooled.

There are two ways to protect the test, and we use both. Where an uncertainty of the simulation can
be estimated, we include it in the test itself. We do this for the parton shower, for the
normalisation of the two-fermion backgrounds and for the finite size of the simulated samples. Where
a deficiency is not covered in this way, we measure instead how large it may be before the test
reports it. We do this for the shower beyond its assigned uncertainty, for the event generator, for
the detector and for the beam.

Every test of this section proceeds in the same way. We build pseudo-data from a deliberately changed
simulation, keep the nominal reference, and compute the spurious significance with the calibration of
Sec.~\ref{sec:calibration}. A value near zero means that the test does not notice the change; a value
of $2$ or more means that the change would be mistaken for a signal. We study, in turn, the parton
shower, the event generator, the two-fermion backgrounds, the size of the simulated samples, the
detector and the beam. A summary of how to read these results closes the section.

\subsection{Parton-shower uncertainty}
\label{sec:modelling}
\paragraph*{The variations.} We begin with the parton shower, which shapes every hadronic Higgs decay
and hence most of the decay-structure features. We describe its uncertainty with three alternative
$Zh$ samples (Table~\ref{tab:samples}). In two of them the strong coupling of the final-state shower
is changed from the value of the Monash tune~\cite{Skands:2014pea}, $\alpha_s^{\rm FSR}=0.1365$, to
$0.143$ and $0.130$, i.e.\ by $\pm5\%$. In the third, the Lund fragmentation parameters are changed
from $a=0.68$, $b=0.98$ to $a=0.60$, $b=0.90$. We use these variations as a representative size of
the shower uncertainty, not as a measured one. Section~\ref{sec:tolerance} gives the tolerance of
the test for a variation of any size.

\paragraph*{Sensitivity to the variations.} These changes are small. A classifier trained to separate
each variation from the nominal sample, with the labels known, reaches an AUC of only $0.526$ for the
two FSR variations and $0.498$ for the Lund variation. Small as they are, however, the differences
are spread over about $10^5$ events, and the test without a modelling uncertainty flags the FSR
variations as anomalies. Pseudo-data built from them give $Z_{\rm cal}=3.24$ (FSR up) and $3.05$
(FSR down) with all 35 features. The Lund variation gives $-0.12$, so it is not seen. With the 14
base features, the FSR-up variation is also flagged ($3.01$), while the FSR-down variation is not
($0.43$). A $5\%$ change in the shower coupling is thus large enough to be mistaken for new physics,
and the test needs to know about it.

\paragraph*{The modelling uncertainty.} We therefore include the variations in the test, as an
uncertainty on the prediction $\lambda$. For this we need to know how $\lambda$ would change if the
reference had been produced with each variation. The varied samples themselves are smaller than the nominal one, with $150\,000$ events each against
$400\,000$, and computing $\lambda$ from them would add their statistical noise to the shift we want
to measure. We therefore keep the large nominal sample and give its events weights that make it look
like the variation.

The weights are obtained with the same property of a classifier that underlies the test itself
(Sec.~\ref{sec:method}). For each variation $v$, a classifier is trained to separate the varied
sample (label 1) from the nominal one (label 0). Its output $s(x)$ then approximates
$p_v(x)/[p_v(x)+p_{\rm nom}(x)]$, so that $r_v(x)=s/(1-s)$ is the ratio of the two densities.
Giving each nominal event the weight $r_v(x)$ reweights the nominal sample to the variation; this
technique is known as DCTR~\cite{Andreassen:2019nnm}. Three precautions make the weights reliable.
They are limited to the range $0.05$--$20$, so that no single event can dominate. They are
normalised to a mean of one, so that they describe only the change of shape, and the change of rate
is taken separately from the ratio of the yields of the two samples. And they are cross-fitted: the
nominal sample is divided into two halves, and each half is weighted by a classifier trained on the
other, so that no event is weighted by a classifier that has seen it. Half of each varied sample is
kept apart from all of this and used only to validate the weights and to build pseudo-data.

With these weights, the uncertainty is computed in every pseudo-experiment, at each threshold. We
recompute the prediction with the reference $Zh$ events reweighted to each variation, which gives
$\lambda_v$ and the shift $\delta_v=\lambda_v-\lambda$, and define
\begin{equation}
	\begin{split}
		\sigma_{\rm mod}^2={}&\max\left(\delta_{\rm up}^2,\,\delta_{\rm down}^2\right)+\delta_{\rm Lund}^2\\
		&+\sum_{k={\rm Bhabha},\,\ell\ell}\left(0.05\,\lambda_k\right)^2 .
	\end{split}
	\label{eq:smod}
\end{equation}
The first two terms describe the parton shower. The two FSR variations are the two directions of a
single parameter, so only the larger of their shifts enters; the Lund variation changes a different
part of the model, and its shift is added in quadrature. The last term is the normalisation
uncertainty of the two-fermion backgrounds explained in Sec.~\ref{sec:twofermion}, with $\lambda_k$
the contribution of process $k$ above the threshold. Because all shifts are computed from the full
nominal reference, $\sigma_{\rm mod}$ is not inflated by the smaller size of the varied samples.

\paragraph*{Validation.} Two checks show that the uncertainty does what it should. First, the
reweighting reproduces the variations. After reweighting, the AUC between the reweighted nominal
sample and the held-out half of each variation is $0.500$ (FSR up), $0.504$ (FSR down) and $0.500$
(Lund). Second, the test now treats the variations as what they are. With the uncertainty included,
pseudo-data built from the held-out variations give $Z_{\rm cal}=1.04$, $0.80$ and $0.08$. A
variation of the size of the uncertainty thus produces about one standard deviation, as it should.

\paragraph*{Size and cost.} We treat the full $\pm5\%$ variation as one standard deviation. This is a
generous size: the FCC-ee run at the $Z$ pole, with of order $10^{12}$ hadronic $Z$
decays~\cite{FCC:2025lpp}, will constrain the final-state shower far more precisely. Even at this
size, the uncertainty costs almost nothing in reach, except for B3 at $m_a=50\GeV$, as we showed in
Sec.~\ref{sec:sensitivity}.

\subsection{How large a mismodelling is tolerated?}
\label{sec:tolerance}
The modelling uncertainty protects the test against the variations we put into it. A real
mismodelling, however, need not have the size of these variations, and it is equally important to
know how large a mismodelling the test tolerates when it is \emph{not} covered. We answer this by
raising the DCTR weights, and the ratio of the rates, to a power $f$, and drawing the $Zh$
pseudo-data from the nominal sample with these weights. This interpolates between the nominal sample
($f=0$) and the variation ($f=1$), and extrapolates beyond it. The interpolation is linear in the
logarithm of the density ratio, so it is exact at $f=0$ and $1$ and indicative in between.

\begin{figure}[t]
	\centering
	\includegraphics[width=\columnwidth]{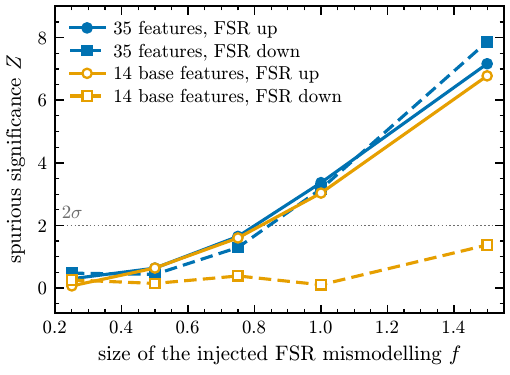}
	\caption{Spurious significance of the test without the modelling uncertainty, for pseudo-data
		reweighted by $r^f$ towards the FSR-up (solid) and FSR-down (dashed) variations, with all 35 features
		and with the 14 base features. $f=1$ corresponds to $\alpha_s^{\rm FSR}$ changed by $\pm5\%$. The dotted
		line marks $Z=2$.\label{fig:tolerance}}
\end{figure}

Figure~\ref{fig:tolerance} shows the spurious significance of the test without the modelling
uncertainty as a function of $f$. With all 35 features it reaches $2$ at $f=0.80$ (FSR up) and $0.84$
(FSR down). Since $f=1$ corresponds to a change of the shower coupling by $0.0065$, the test thus
tolerates a mistuning of $|\Delta\alpha_s^{\rm FSR}|\approx0.005$ before it reports a $2\sigma$
anomaly. The base features are less sensitive; for FSR down they never reach $2$ in the range shown.
Read the other way round, a shower coupling known to be better than about $0.005$ cannot fake a signal,
even without the modelling uncertainty.

The shower variations change one parameter at a time, and they leave the rest of the simulation as it
is. A real simulation can be wrong in several respects at once, and the strongest test of this kind
is therefore a different event generator, to which we now turn.

\subsection{Alternative event generators}
\label{sec:generators}
We use two alternative generators, and they probe different parts of the simulation.
\textsc{Herwig} replaces almost everything that follows the hard process: the shower, the
hadronisation and the hadron decays. \textsc{Whizard} does the opposite: it replaces the hard
process and the ISR, and keeps our \textsc{Pythia} shower. Together they cover both ends of the
simulation of a $Zh$ event.

\paragraph*{\textsc{Herwig}.} The \textsc{Herwig} sample differs from the nominal one in the ISR, the
parton shower, the cluster hadronisation and the hadron decays. Its total cross section is set to the
\textsc{Pythia} value, so the test probes differences in the event shapes and in the selection
efficiency; after the selection the \textsc{Herwig} yield is $4.8\%$ above the nominal one. The
difference in the event shapes is large. In our $Zh$ samples the mean charged multiplicity of
\textsc{Herwig} is $8.0\%$ below that of \textsc{Pythia}. To find the origin of this difference, we
compared the two generators at the $Z$ pole, with the same settings and no ISR, where the
multiplicity has been measured precisely. There \textsc{Herwig}~7.3.0 with its default tune gives a
mean charged multiplicity of $19.41$, against $20.42$ for \textsc{Pythia} and $20.76\pm0.16$
measured at LEP~\cite{ParticleDataGroup:2024cfk}. The default tune of \textsc{Herwig} thus already
underestimates the multiplicity of hadronic $Z$ decays.

The test reports the difference with great significance: $Z_{\rm cal}=29.0$ for the frozen method,
$47.1$ for all features without the modelling uncertainty and $21.5$ for the base features. The
modelling uncertainty does not absorb it, and no simple reweighting would. Even a DCTR reweighting
trained towards \textsc{Herwig} itself reproduces the difference only in part: the AUC between the
two samples drops from $0.657$ to $0.535$, not to $0.5$.

We do not take this as a failure of the method. The default tune of \textsc{Herwig} lies $6.5\%$, or
$8.4$ standard deviations, below the LEP multiplicity measurement, and the test detects exactly this
excluded difference. The useful question is therefore not whether the test sees \textsc{Herwig}, but
how much of the difference it tolerates. We answer it with the interpolation of
Sec.~\ref{sec:tolerance}, now towards \textsc{Herwig}, and give the result after the second
generator, so that both can be placed on one scale.

\paragraph*{\textsc{Whizard}.} The \textsc{Whizard} sample uses the same shower and hadronisation as the
nominal sample. It differs in the hard process and in the ISR model, which shapes the recoil mass,
the visible energy and the missing momentum, among the strongest features. Its selected yield is
$1.5\%$ above the nominal one; the difference comes from the $Z$ line shape in the window on
$\mll$. Its mean charged multiplicity agrees with the nominal one to $0.07\%$.

Here the test sees nothing: $Z_{\rm cal}=0.47$ for the frozen method, $0.13$ for all features without the modelling uncertainty and
$0.18$ for the base features. The AUC between the two samples is $0.508$ before and $0.504$ after
reweighting, so the two samples are nearly indistinguishable even to a classifier that knows which is
which. Even with the difference amplified by $f=1.5$, the significance stays at $1.44$ (frozen) and
$1.66$ (all features without the modelling uncertainty). The ISR model of \textsc{Pythia} is thus not a source of spurious signals at
this luminosity.

\begin{figure}[t]
	\centering
	\includegraphics[width=\columnwidth]{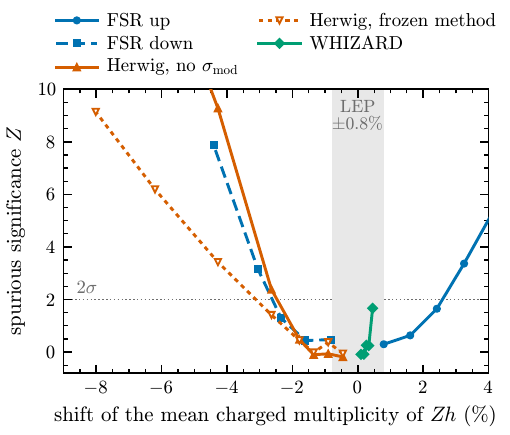}
	\caption{Spurious significance versus the shift of the mean charged multiplicity of the $Zh$
		pseudo-data, for pseudo-data interpolated towards the FSR variations and \textsc{Herwig}, and for the
		\textsc{Whizard} sample with the difference scaled by $f$. All curves use all 35 features without the
		modelling uncertainty, except the dotted \textsc{Herwig} curve (frozen method). The grey band is the
		$\pm0.8\%$ precision of the LEP measurement at the $Z$ pole; the dotted line marks $Z=2$.
		\textsc{Whizard} differs in the kinematics rather than in the multiplicity, hence its nearly vertical
		curve.\label{fig:generator}}
\end{figure}

\paragraph*{A common scale.} We can now answer the question left open for \textsc{Herwig}.
Figure~\ref{fig:generator} brings the generator and shower tests onto one axis: the spurious
significance against the shift of the mean charged multiplicity of the $Zh$ pseudo-data. The FSR
variations reach $Z=2$ at shifts of $+2.6\%$ ($f=0.80$) and $-2.6\%$ ($f=0.84$). The interpolation
towards \textsc{Herwig} reaches $Z=2$ at $f=0.28$ without the modelling uncertainty and at $f=0.35$
with it, i.e.\ at shifts of $-2.4\%$ and $-3.0\%$. The \textsc{Whizard} curve is nearly vertical,
because it changes the kinematics and not the multiplicity.

The shower variations and \textsc{Herwig} change the simulation in quite different ways, yet on this
axis they meet at nearly the same point. Read this way, the test tolerates a mismodelling of the
multiplicity of about $2.5$--$3\%$, whatever its origin. This is larger than the $0.8\%$ precision of
the LEP measurement at the $Z$ pole~\cite{ParticleDataGroup:2024cfk}, and comparable to the present
$1.6\%$ difference between \textsc{Pythia} and LEP. A generator tuned to the LEP data, and later to
the FCC-ee $Z$-pole data, is therefore adequate for the test, while an untuned generator is not. This
is the requirement the test places on the simulation of the Higgs decays.

\subsection{Two-fermion backgrounds}
\label{sec:twofermion}
The generator tests concern the SM Higgs decays, which make up most of the reference. The
backgrounds need a test of their own, and among them the two-fermion processes deserve particular
attention because of the way they enter the selection. A Bhabha or $\mu\mu$ event has no charged
particle in its recoil system after the two leptons of the $Z$ candidate are removed. It passes the
requirement of two charged tracks only when a radiated photon splits into a charged pair in the QED
shower (Sec.~\ref{sec:composition}). The rate of these events is therefore set by how often the
shower produces such a splitting, and this is not a quantity that the hard process fixes. It depends
on details of the shower, above all on the scale at which the shower starts, which limits how hard
its emissions can be.

We therefore vary this starting scale, multiplying it by $0.5$ and by $2$. For Bhabha scattering, the
ISR is taken from \textsc{Whizard}, and the photons that split are radiated by the final-state shower
of \textsc{Pythia}; we vary its scale through the parameter \texttt{TimeShower:pTmaxFudge}. For the
$\mu\mu$ sample both showers come from \textsc{Pythia}, so we vary the initial-state shower as well,
through \texttt{SpaceShower:pTmaxFudge}. The varied samples are made to differ from the nominal ones
only in the shower. For Bhabha scattering we shower the same \textsc{Whizard} events again, and for
$\mu\mu$ we use the random seeds of the nominal sample. Differences between a varied and a nominal
sample then reflect the change of the scale rather than statistical fluctuations of the generated
events.

The variations change the rate of these events, but not their shape. The selected Bhabha yield changes by $+4.0\%$ and $+4.1\%$ when the scale is multiplied by $0.5$ and by $2$, respectively, and the $\mu\mu$ yield by $-2.4\%$ and $-1.0\%$. To test the shapes, we compare every feature distribution of each varied sample with the
nominal one in a Kolmogorov--Smirnov test. None of the tests gives a $p$-value below $10^{-3}$, so
none shows a significant difference in shape. Since only the rate changes, the appropriate
description of this uncertainty is a normalisation uncertainty. We assign $5\%$ to each of the
two backgrounds; it is the last term of Eq.~\eqref{eq:smod}. This value covers the largest yield
change of the scale variations, $4.1\%$, and also the $3.7\%$ difference between our Bhabha cross
section and that of the FCC-ee central production (Sec.~\ref{sec:smsamples}).

\subsection{Size of the simulated samples}
\label{sec:mcstat}
The last uncertainty included in the test comes not from the physics of the simulation but from its
size. The term $\sigma_\lambda$ in Eq.~\eqref{eq:Z} reflects the finite number of simulated events.
It is dominated by the process with the largest weight per simulated event among those that populate
the top of the classifier score. This was at first the Bhabha sample. With $6\times10^7$ generated
events, each simulated Bhabha event represented about $15$ expected events in a quarter of the
sample. The classifier learnt such individual heavy events, which then contributed $97\%$ of
$\sigma_\lambda^2$ above the $0.1\%$ threshold, and $\sigma_\lambda$ was more than twice
$\sqrt\lambda$. We therefore enlarged the sample to $3.6\times10^8$ events, which lowers the weight
per event by a factor of six.

With the final samples, the problem is gone. Above the top-$0.1\%$ threshold $\lambda=82.7$ and
$\sigma_\lambda^2=79$, so the Monte Carlo uncertainty is now about equal to the statistical one. The
Bhabha sample contributes $31\%$ of $\sigma_\lambda^2$, and $ZZ$ $47\%$. The expected events above
this threshold are themselves $44\%$ $ZZ$, $26\%$ $Zh$ and $24\%$ Bhabha events, so the top of the
score is not dominated by any single process. Above the top-$1\%$ threshold $\lambda=830.9$ and
$\sigma_\lambda^2=773$. Our numbers include the present Monte Carlo uncertainty in full; a real
analysis would use larger samples still, which would improve the reach somewhat.

So far we have examined the simulation of the physics, and the statistical precision of the
simulated samples. The remaining tests concern the simulation of the experiment itself: the detector
and the beam.

\subsection{Detector response}
\label{sec:detector}
\begin{figure*}[t]
	\centering
	\includegraphics[width=\textwidth]{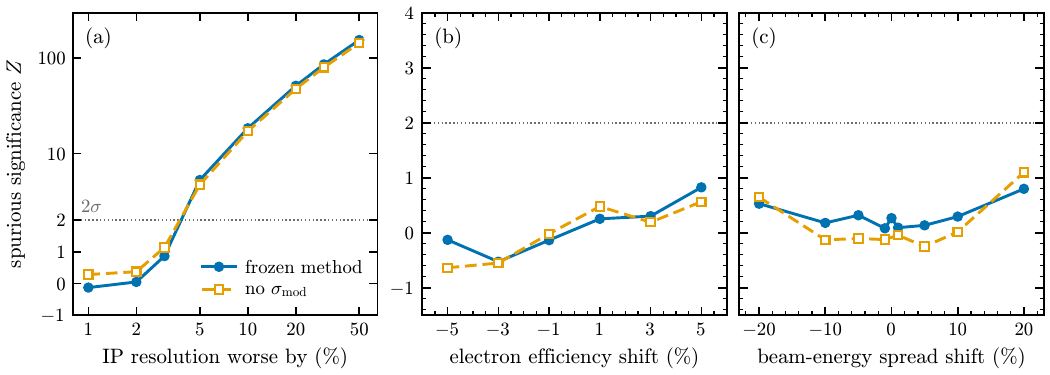}
	\caption{Spurious significance for pseudo-data with a changed detector or beam, against the nominal
		reference: (a) impact-parameter resolution worse by the given percentage; (b) electron efficiency
		shifted by the given percentage; (c) beam-energy spread shifted by the given percentage. The
		legend of (a) applies to all panels. In (a) the vertical axis is linear below $2$ and logarithmic
		above. The dotted line marks $Z=2$.\label{fig:detector}}
\end{figure*}

Two parts of the detector simulation matter most for the test. The decay-structure features depend
on the detector above all through the impact parameters of the tracks, and the selection depends on
the lepton identification. We test the two in the same way as the generator: the pseudo-data are
built from a changed detector response, and the reference stays nominal. The results are shown in
Fig.~\ref{fig:detector}.

\paragraph*{Impact-parameter resolution.} The lifetime tag relies on the quoted errors of the impact
parameters: a track counts as displaced when its impact parameter is large compared with its error.
If the data were measured less precisely than the simulation assumes, tracks from the primary vertex
would appear displaced more often. We imitate such a miscalibration in the pseudo-data. To the
transverse and longitudinal impact parameters of every track we add Gaussian noise of width
$\sigma\sqrt{K^2-1}$, where $\sigma$ is the quoted error, which we leave unchanged. Since independent
Gaussian spreads add in quadrature, the true spread becomes $K\sigma$, while the error assumed in the
analysis remains $\sigma$. The width of the pull distribution $d_0/\sigma_{d_0}$ thus grows from
one to $K$. We call this a resolution worse by $100(K-1)\%$; a resolution worse by $5\%$ means
$K=1.05$. Only the four lifetime-tag features change; all other features of the same events are
identical. Any reaction of the test is therefore due to the lifetime tag alone.

The test is very sensitive to this change (panel a). A resolution worse by $1\%$ or $2\%$ gives
$Z_{\rm cal}=-0.13$ and $+0.05$, indistinguishable from the null. At $3\%$ it gives $0.86$, at $5\%$
already $5.3$, and at $10\%$ $18.4$. The significance reaches $2$ at about $3.4\%$. The reason lies in
the Gaussian tails. A pull width larger by $5\%$ raises the fraction of tracks with $|d_0/\sigma|>3$
from $0.27\%$ to $0.42\%$. This feeds directly into the counts of displaced tracks, and at the top
$1\%$ of the score the pseudo-data then contain about $1100$ events where $831$ are expected. The
modelling uncertainty does not help here, since the shower variations do not touch the impact
parameters: without it the values are nearly the same.

After the multiplicity of Sec.~\ref{sec:generators}, this defines the second requirement of the test:
the impact-parameter resolution of the reference must match that of the data to about $3\%$. Such a
calibration is standard. The resolution is measured in data, for example from the negative side of
the impact-parameter distribution of light-flavour jets, where lifetime plays no role; this was done
at LEP~\cite{DELPHI:2002tzi}, and similar methods are used at the LHC~\cite{ATLAS:2015thz}. FCC-ee
will provide an enormous sample of such jets at the $Z$ pole. The requirement therefore concerns how
the analysis is done, not whether it can be done. We keep the frozen method unchanged and state this
tolerance as a condition, rather than add an uncertainty on the resolution to the test.

\paragraph*{Electron efficiency.} The lepton identification behaves very differently. We change the
efficiency of each electron in the pseudo-data by $\pm1$, $\pm3$ and $\pm5\%$. This changes the yield
of $Z\to ee$ events, which are $48.4\%$ of the sample, by twice that amount. The test hardly reacts
(panel b): the largest value is $Z_{\rm cal}=0.83$, at $+5\%$. The reason is that the efficiency
changes how many events there are, but not what their recoil systems look like. A uniform change of the yield by a few per cent shifts the counts above the thresholds by no more than
their statistical uncertainty, and is therefore not mistaken for a signal.

\subsection{Beam-energy spread}
\label{sec:bes}
The last test concerns the beam. The beam-energy spread enters the recoil mass, the missing energy and
the missing mass squared (Sec.~\ref{sec:samples}). A wrong spread in the reference would make these
distributions narrower or wider than in the data. This makes it a test of the same kind as the
impact-parameter resolution, a change in the width of a distribution, and the result of that test
warns us that small changes in width can matter.

We imitate a wrong spread in the same way as a wrong resolution. Each event carries its random shift
$\delta$ of the collision energy (Sec.~\ref{sec:samples}). In the pseudo-data we multiply this shift
by a factor $k$, so that their spread becomes $k\,\sigma_{\sqrt s}$, and recompute the three features
event by event; the reference keeps the nominal spread. A factor $k=1.2$ thus describes data whose
spread is $20\%$ larger than the reference assumes, and $k=0.8$ data whose spread is $20\%$ smaller.
We do not repeat the selection after the change, so that the pseudo-data contain the same events as
before; the events whose recomputed recoil mass falls outside the window are at most $0.3\%$ of the
Bhabha events and $0.03\%$ of the $Zh$ events, at $k=1.2$. As a check of the procedure, $k=1$
reproduces the nominal features exactly and gives $Z_{\rm cal}=0.27$, a value typical of the null.
We then vary $k$ from $0.80$ to $1.20$.

The relevant range is set by how well the spread will be known. The FCC-ee Higgs analyses assume
that it will be known to $1\%$~\cite{Li:2025kjy}, since it is measured in situ from the longitudinal
boost of dimuon events~\cite{Blondel:2019jmp}. For $k=0.99$ and $1.01$ we find $Z_{\rm cal}=0.08$
and $0.09$. Even a spread wrong by $20\%$, $k=0.80$ or $1.20$, gives at most $Z_{\rm cal}=1.1$
(panel c), with or without the modelling uncertainty. The test therefore places no requirement on the
knowledge of the spread beyond what is already planned.

The contrast with the impact parameters, although both are changes of a width, has a clear origin.
A spread wrong by $10\%$ moves the recoil mass by only $34\,$MeV (root mean square), which is small
next to the lepton momentum resolution and the ISR tail. A wrong impact-parameter resolution, by
contrast, changes the population of a Gaussian tail that the classifier uses directly.

Three features of the beams remain outside this study. The beamstrahlung tail of the luminosity
spectrum, the crossing angle of the beams and the smearing of the interaction point are not simulated
here. They are properties of the luminosity spectrum and of the beam geometry. A real analysis would
take them from the measured spectrum and from dimuon events~\cite{Blondel:2019jmp}, for the reference
as for the data. We note this as a limitation of the present study.

\subsection{How to read these tests}
\label{sec:robustsummary}
The tests of this section fall into three groups. First, the test is insensitive to several changes
that are large compared with the expected uncertainties: the ISR model and hard process
(\textsc{Whizard}), the normalisation of the electron channel and the beam-energy spread. Second, the
test reacts to uncertainties that can be estimated, and these are included in it. The modelling
uncertainty absorbs a $\pm5\%$ change of the shower coupling at almost no cost in reach, and the
normalisation of the two-fermion backgrounds and the finite size of the simulated samples enter the
test in the same way. Third, the test is sensitive to two quantities that the simulation alone cannot
fix: the charged multiplicity of the Higgs decays, which must be modelled to about $2.5$--$3\%$, and
the impact-parameter resolution, which must be calibrated to about $3\%$. Both requirements can be
met with the FCC-ee $Z$-pole data, and both are conditions for the analysis, not obstacles to it.

With these conditions, the reach of Sec.~\ref{sec:results} is the reach of a test that can be
trusted. The next section compares it with that of a search that knows the signal.
\section{The price of not knowing the signal}
\label{sec:comparison}

In the introduction, we named the price of generality as the third difficulty of a signal-agnostic
test: a test that does not know the signal must be less sensitive than a search designed for it. The
previous sections established what the test reaches and under which conditions it can be trusted. This
section measures the price. We first compare the frozen method with a classifier that knows the
signal but is otherwise identical, so that the difference is due to the knowledge of the signal
alone. We then compare both with dedicated projections from the literature, and finally with the
global fit of the Higgs couplings.

\subsection{Supervised baseline}
\label{sec:supervised}
To isolate the effect of not knowing the signal, we keep everything in the pipeline fixed: the 35
features, the modelling uncertainty, the division into quarters, the two thresholds and the
statistic of Eq.~\eqref{eq:Z}. Only the training changes. In every pseudo-experiment one classifier
per benchmark is trained on simulated signal events against the reference-training quarter, with
the same classifier settings. The signal events used in the training are never used in the
pseudo-data, and the pseudo-data are never used in the training. Each pseudo-experiment then yields
one value of the statistic without signal and one at each $\BR$, from the same classifier. Because
each supervised classifier selects a different region of the feature space, its null is different
too. Every benchmark thus has its own null of 100 pseudo-experiments and its own calibration.

Table~\ref{tab:supervised} compares the two. Knowing the signal improves the $3\sigma$ reach by a
median factor of $3.6$, with a range from $1.3$ to $9.7$. This factor is the price of generality in
our setup. Put differently, a classifier built for one benchmark would reach a branching ratio a few
times smaller, but only for that benchmark, and a separate classifier would be needed for every
signal one wishes to cover.
\begin{table*}[t]
	\caption{Branching ratio (in units of $10^{-3}$) at which the median pseudo-experiment reaches
		$2\sigma$ and $3\sigma$, for the signal-agnostic frozen method and for a supervised classifier trained
		on each benchmark with the same features, modelling uncertainty, thresholds and statistic. The last
		column is the ratio of the two $3\sigma$ reaches. Supervised: 100 pseudo-experiments per benchmark,
		each benchmark calibrated with its own null.\label{tab:supervised}}
	\centering
\begin{tabular}{llccccc}
\hline\hline
 & & \multicolumn{2}{c}{signal-agnostic} & \multicolumn{2}{c}{supervised} & ratio \\
benchmark & & $2\sigma$ & $3\sigma$ & $2\sigma$ & $3\sigma$ & ($3\sigma$) \\
\hline
B1 $h\to aa\to 4b$ & $m_a=15$ GeV & 3.0 & 3.7 & 0.68 & 1.0 & 3.6 \\
 & $m_a=30$ GeV & 3.5 & 4.3 & 0.77 & 1.1 & 3.8 \\
 & $m_a=50$ GeV & 3.1 & 3.8 & 0.93 & 1.3 & 3.0 \\
B2 $h\to aa\to b\bar b\tau\tau$ & $m_a=15$ GeV & 9.3 & 10.3 & 0.69 & 1.1 & 9.7 \\
 & $m_a=30$ GeV & 10.4 & 11.1 & 0.80 & 1.1 & 9.7 \\
 & $m_a=50$ GeV & 7.0 & 8.5 & 0.84 & 1.2 & 6.9 \\
B3 $h\to aa\to 4g$ & $m_a=15$ GeV & 4.2 & 5.0 & 0.65 & 0.99 & 5.1 \\
 & $m_a=30$ GeV & 5.2 & 5.8 & 1.1 & 1.6 & 3.5 \\
 & $m_a=50$ GeV & 8.7 & 11.3 & 2.1 & 3.1 & 3.6 \\
B4 $h\to aa\to \gamma\gamma gg$ & $m_a=15$ GeV & 1.3 & 1.6 & 0.80 & 1.1 & 1.4 \\
 & $m_a=30$ GeV & 1.2 & 1.4 & 0.70 & 1.1 & 1.3 \\
 & $m_a=50$ GeV & 1.3 & 1.6 & 0.68 & 1.0 & 1.6 \\
B5 dark shower & $r_{\rm inv}=0$ & 5.8 & 6.7 & 0.95 & 1.4 & 4.8 \\
 & $r_{\rm inv}=0.3$ & 7.3 & 8.6 & 1.2 & 1.8 & 4.8 \\
B6 $h\to\chi_2\chi_1$ & $\Delta m=10$ GeV & 3.1 & 3.5 & 1.1 & 1.6 & 2.1 \\
 & $\Delta m=40$ GeV & 4.4 & 5.1 & 0.97 & 1.4 & 3.6 \\
\hline\hline
\end{tabular}

\end{table*}

The factor varies with the benchmark in an understandable way. It is smallest for B4
($1.3$--$1.6$): its diphoton events are so distinct that the agnostic classifier finds nearly the
same region as the supervised one. It is largest for B2 ($6.9$--$9.7$): its signal has no single
sharp handle among our generic features, so a classifier must be told what to combine. For the other
benchmarks it lies between $2.1$ and $5.1$. The price is thus low where a signal stands out in one
feature, and high where it is spread thinly over many.

The supervised baseline also explains the weakest benchmark of the frozen method. For B3 at
$m_a=50\GeV$ the supervised classifier selects the gluon-like phase space that is most sensitive to
the parton shower. There, at the top-$1\%$ threshold, the modelling uncertainty is
$\sigma_{\rm mod}=214$ events on $\lambda=831$, against $81$ for B1 at $m_a=30\GeV$ and $12$ for B4.
Its null is correspondingly narrow (standard deviation $0.29$, $3\sigma$ at $T=1.19$), while the nulls
of the other benchmarks have standard deviations of $0.53$ to $1.01$. This benchmark is limited by the
modelling uncertainty even when the signal is known, which is consistent with its flat luminosity
dependence in Sec.~\ref{sec:lumi}. Its weakness is therefore a property of the signal, not of the
signal-agnostic approach.

\subsection{Dedicated projections}
\label{sec:literature}
The supervised baseline is still our own analysis, with our features and our uncertainties. To see
how both compare with the best that has been projected, we turn to dedicated studies by others. The
reference study of prompt exotic Higgs decays at future $\ee$ colliders is that of Liu, Wang and
Zhang~\cite{Liu:2016zki}. It uses dedicated cut-based analyses with $Z\to ee,\mu\mu$, as we do, and
quotes 95\% CL exclusion limits with statistical uncertainties only. Its FCC-ee numbers are
extrapolated from a CEPC simulation to $30\abinv$. We rescale them to our $10.8\abinv$ with
$L^{-1/2}$, a factor of $1.67$, and compare them with our $2\sigma$ reach at $m_a=30\GeV$ in
Table~\ref{tab:literature}.

\begin{table}[t]
	\caption{Comparison with the dedicated FCC-ee projections of Ref.~\cite{Liu:2016zki} (95\% CL,
		statistics only, rescaled from $30$ to $10.8\abinv$) at $m_a=30\GeV$: $2\sigma$ reach of the frozen
		method and of the supervised classifier of Sec.~\ref{sec:supervised}, in units of $10^{-3}$. Our B2
		also contains $4b$ and $4\tau$ decays (Sec.~\ref{sec:benchmarks}). For $jj+E_{\rm miss}$ we use B6
		with $\Delta m=40\GeV$; Ref.~\cite{Liu:2016zki} has a $10\GeV$ invisible state, ours has
		$20\GeV$.\label{tab:literature}}
	\begin{ruledtabular}
		\begin{tabular}{lccc}
			final state & Ref.~\cite{Liu:2016zki} & frozen & supervised \\
			\hline
			$(b\bar b)(b\bar b)$, B1 & 0.5 & 3.5 & 0.77 \\
			$(b\bar b)(\tau\tau)$, B2 & 0.3 & 10.4 & 0.80 \\
			$(jj)(jj)$, B3 & 1.2 & 5.2 & 1.1 \\
			$(jj)(\gamma\gamma)$, B4 & 0.05 & 1.2 & 0.70 \\
			$jj+E_{\rm miss}$, B6 & 0.3 & 4.4 & 0.97 \\
		\end{tabular}
	\end{ruledtabular}
\end{table}

The frozen method needs branching ratios larger by factors of about $4$ to $35$. The supervised
baseline splits this factor into two parts: the step from the frozen method to the supervised one,
which is the price of generality, and the step from the supervised method to the dedicated
projection, which is a difference between analyses. For the four-body hadronic modes the second step
is small. The supervised reach agrees with the dedicated projection, within a factor of $1.5$ for
$4b$ and equal for four jets, so there the whole gap is the price of generality. For $b\bar b\tau\tau$
and $jj+E_{\rm miss}$ the supervised reach is a factor of about $3$ weaker, and for $\gamma\gamma jj$
a factor of $14$. The latter gap belongs to the analysis, not to the agnostic approach: a cut on a
narrow diphoton peak, without systematic uncertainties, does far better than any classifier on 35
features with a modelling uncertainty.

The second step should not be read too literally, because the comparison is not like for like, and
the differences favour the dedicated numbers. They include no systematic uncertainties; our reach
includes the modelling uncertainty and the Monte Carlo statistics. They test one fixed hypothesis;
our statistic includes the look-elsewhere effect of the two thresholds. And their FCC-ee numbers are
a statistics-only extrapolation rather than a simulation of FCC-ee. Part of the factor is therefore
not a price of generality at all.

For context, Ref.~\cite{Liu:2016zki} also lists projections for $100$ or $300\fb^{-1}$ of LHC data,
mostly taken from Ref.~\cite{Curtin:2013fra}: $0.2$ for $4b$, $0.1$ for four jets and
$10^{-2}$ for $\gamma\gamma jj$. The signal-agnostic test at FCC-ee is stronger by factors of about
$60$, $20$ and $8$, without having been designed for any of these final states. Projections for the
full luminosity of the high-luminosity LHC would be stronger than these numbers.

\paragraph*{The global fit.} At the other end of the scale stands the global fit of the Higgs
couplings, which is sensitive to any exotic decay, whatever its final state. Combined with the
high-luminosity LHC, the FCC-ee measurements at $240\GeV$ are expected to constrain the branching
ratio into untagged states to $1.2\%$ at 95\% CL~\cite{deBlas:2019rxi}. The $2\sigma$ reach of the
frozen method lies below this value for all sixteen benchmarks, between $1.2\times10^{-3}$ and
$1.04\times10^{-2}$ (Table~\ref{tab:supervised}). For the decays it can see, the signal-agnostic
test is therefore more sensitive than the global fit, by a factor of up to about ten, and, unlike the
fit, it identifies the events that deviate from the SM. The two are complementary, because the fit
also covers decays that our selection removes, such as invisible decays and decays without charged
tracks.

\paragraph*{Other single-signature studies.} Other recent FCC-ee studies target single signatures
and are not directly comparable. A cut-based search for soft unclustered energy patterns in the same
$Zh$ setup~\cite{Senol:2026ipa} finds expected 95\% CL limits from $2.8\times10^{-5}$ to
$2.8\times10^{-3}$, over a grid of dark-meson masses of $1$--$8\GeV$ and dark-sector temperatures.
The strongest limits, $(3$--$5)\times10^{-5}$, hold for showers of more than about 17 dark mesons, a
lighter and more populous dark sector than our B5. Searches for long-lived dark
scalars~\cite{Ripellino:2024iem} and for dark photons~\cite{Gallen:2026vko} exploit signatures, such
as displaced vertices, that our prompt benchmarks do not have. These studies show how far a targeted
search on one model goes. Our test is complementary: it covers all six of our signatures, and
signatures nobody has targeted, with one analysis.

Taken together, these comparisons place the test in the gap described in the introduction. It reaches
branching ratios well below those probed by the global fit, for any Higgs decay with a visible final
state, and it pays for this generality with a factor of a few in reach relative to a search that
knows the signal.

\section{Conclusions}
\label{sec:conclusions}

We have studied a signal-agnostic search for exotic Higgs decays at FCC-ee. The search uses the
sample of Higgs bosons tagged by the recoil mass against a $Z\to ee,\mu\mu$ decay, which is unbiased
with respect to the Higgs decay, so that any exotic decay with a visible final state is present in it.
A classifier is trained to distinguish this sample from a simulated SM reference without any signal
labels, and its output is turned into a counting test calibrated with pseudo-experiments. We draw the
following conclusions, in the order in which the results were presented.

First, the test is correctly calibrated. Its null distribution, from 1000 pseudo-experiments, is
described by a bivariate Gaussian model of the two threshold counts, including its tail. Each setting
we studied is calibrated with its own null in the same way, so that all quoted significances can be
compared directly.

Second, on this calibrated footing, the test finds all sixteen benchmark points without having been
told what to look for. With $10.8\abinv$, the full background simulation and the parton-shower
uncertainty included, it reaches $3\sigma$ for exotic branching ratios between $1.4\times10^{-3}$ and
$1.1\times10^{-2}$. The decays with photons, with $b$ quarks or with missing energy are found first.
The decays into $b\bar b\tau\tau$, the dark shower with invisible dark mesons, and the decay into four
gluons from the heaviest pseudoscalar are found last.

Third, the sensitivity rests on features that describe the structure of the Higgs decay: jet
resolutions and masses, event shapes, a lifetime tag and isolated photons. With event-level
quantities alone, only three of the sixteen points are found below a branching ratio of $10^{-2}$.

Fourth, the reach is set by the data, not by the details of the classifier. An ensemble of
classifiers, lower-dimensional views of the features and other thresholds change it by a few per
cent in the median, and by at most about $30\%$ for single benchmarks. The reach scales with the
luminosity as $L^{-0.36}$ in the median, more slowly than the statistical $L^{-1/2}$, because the
modelling and Monte Carlo uncertainties already matter at the full luminosity.

Fifth, the test is robust against the mismodelling allowed by existing data, with two quantified
conditions. It does not respond to the ISR model and the hard process, to a few-per-cent change of
the electron efficiency, or to a beam-energy spread wrong by up to $20\%$. It does respond to the
parton shower, but a modelling uncertainty built from shower variations restores its calibration at
almost no cost in reach. Beyond these, it requires that the charged multiplicity of Higgs decays be
modelled to about $2.5$--$3\%$, and that the impact-parameter resolution of the reference be
calibrated to about $3\%$. An untuned generator such as \textsc{Herwig}~7.3.0 with its default
settings, which misses the LEP multiplicity by $6.5\%$, does not meet the first condition.

Sixth, the price of not knowing the signal is a factor of $3.6$ in branching ratio, in the median over
the benchmarks, relative to a classifier that knows the signal but is otherwise identical. The factor
ranges from $1.3$ for the diphoton decays to $9.7$ for $b\bar b\tau\tau$. With supervision our pipeline
reproduces the dedicated projections for the four-body hadronic decays, so for these decays the
remaining gap to a dedicated search is entirely the price of generality. At the other end of the
scale, the $2\sigma$ reach of the test lies below the $1.2\%$ expected from the global fit of the
Higgs couplings for every benchmark, by a factor of up to about ten.

Taken together, these results show that a signal-agnostic search in the recoil-tagged Higgs sample
is feasible at FCC-ee. It reaches branching ratios from about $10^{-3}$ to $10^{-2}$ across very
different signatures with a single analysis. Its main requirements are a well-tuned simulation of
Higgs decays and a calibrated detector, both of which the FCC-ee $Z$-pole run can provide. It thus
fills the gap between the two existing approaches. It complements the dedicated searches, which set
the best limits on the signals they target, by guarding against the signals that no one has targeted;
and it complements the global fit, which covers every decay at the per-cent level, by reaching far
lower branching ratios for decays with a visible final state.

Several extensions are natural. A network that acts directly on the jets or the particles of the
event~\cite{Komiske:2018cqr,Qu:2022mxj} could use information that the engineered features miss; the
four Durham jets and the particle-flow candidates of every event are stored for this purpose,
although a first study with a Deep Sets network gave no gain (Sec.~\ref{sec:variations}). Features
for displaced vertices would extend the test to long-lived particles, which our prompt benchmarks do
not cover. The beam effects not simulated here, the beamstrahlung tail and the crossing angle, should
be included with the measured luminosity spectrum. Finally, the same strategy could be applied at the
other FCC-ee energies, or to the $Z\to\nu\bar\nu$ and $Z\to q\bar q$ channels, at the cost of a less
clean Higgs tag.

\begin{acknowledgments}
	The work of R.S. is fully supported by the Anusandhan National Research Foundation, Advanced Research Grant (ANRF/ARG/2025/005801/PS). The authors acknowledge the use of Claude Opus 5.5 by Anthropic for assistance with coding and to edit the manuscript for clarity. The contributions have been thoroughly verified by the authors, and the authors take full responsibility for the content of this article.
\end{acknowledgments}

\appendix
\section{Fixed settings of the method}
\label{app:settings}

This appendix lists every setting of the frozen method, so that the test can be reproduced. The
procedure itself is described in Secs.~\ref{sec:method} and~\ref{sec:modelling}; here we give only
the values that the text leaves out. All settings were fixed before the benchmarks were analysed,
and none was tuned on them.

\paragraph*{Anomaly classifier.} We use \textsc{XGBoost}~\cite{Chen:2016btl} with the histogram
algorithm, 300 trees of depth 4, a learning rate of $0.05$, row and feature subsampling of $0.8$, and
a minimum child weight of $20$, with the default regularisation of \textsc{XGBoost}. A new random
state is drawn for every pseudo-experiment. The pseudo-data (label 1) and the reference (label 0)
enter the training with the reference weighted to the same total as the pseudo-data.

One of these settings deserves a word of explanation. The minimum child weight sets the smallest sum of the second derivatives of the loss, roughly the
total weight of events, that a leaf of a tree may hold, and we keep it small on purpose. At $\BR=10^{-3}$ the training half contains only between 45 and 52 signal events (28 for the compressed B6 point), and a large minimum leaf weight would prevent the classifier from isolating such a small
cluster.

\paragraph*{Pseudo-experiments.} Each simulated sample is divided at random into four quarters,
anew in every pseudo-experiment. The classifier is trained on the two training quarters and applied
to the two test quarters, on which the events above the thresholds are counted
(Sec.~\ref{sec:test}). The thresholds are at the top $1\%$ and $0.1\%$ of the weighted reference.

\paragraph*{Modelling uncertainty.} The DCTR classifiers of Sec.~\ref{sec:modelling} use a larger
model than the anomaly classifier, since each has a full varied sample to learn from: \textsc{XGBoost}
with 400 trees of depth 5, a learning rate of $0.05$, row and feature subsampling of $0.8$ and a
fixed random state. Each is trained on half of a varied sample against the nominal $Zh$ sample; the
other half is kept for validation and pseudo-data. The weights are cross-fitted on two halves of the
nominal sample, limited to the range $0.05$--$20$ and normalised to a mean of one; the change of rate
is taken from the ratio of the yields. The normalisation uncertainty of the Bhabha and $\ell\ell$
backgrounds is $5\%$ each. The \textsc{Herwig} and \textsc{Whizard} samples never enter the
modelling uncertainty.

\paragraph*{Statistics of the runs.} The number of pseudo-experiments depends on what a run is used
for. The null distributions of the frozen method and of the comparison settings use 1000
pseudo-experiments, those of the ensemble and multi-view tests 300, and those of the luminosity scan
500. Each signal point uses 20 pseudo-experiments, each validation and stress test 50, and each point
of a tolerance curve 30. The supervised baseline uses 100 pseudo-experiments. Every run has a fixed
random seed, so that each pseudo-experiment can be repeated exactly.

\section{Choice of thresholds}
\label{app:thresholds}

The two thresholds of the frozen method, the top $1\%$ and the top $0.1\%$ of the reference, were
fixed in advance. The comparison in this appendix was made after the method was frozen, and it did
not change the thresholds; its purpose is only to show how much the results depend on this choice.
We repeat the full test with a looser pair (top $2\%$ and $0.2\%$) and a tighter pair (top $0.5\%$
and $0.05\%$). Each pair has its own null of 1000 pseudo-experiments and uses the same random seeds
as the frozen method, so that the pseudo-experiments are paired.

The nulls are very similar. Their means are $+0.39$ and $+0.41$ and their standard deviations $0.77$
and $0.85$, against $+0.39$ and $0.78$ for the frozen thresholds. The values of $T$ that correspond to
$3\sigma$ are $2.81$ and $2.99$, against $2.87$. Any difference in reach therefore comes from the
signals, not from the calibration.

Table~\ref{tab:thresholds} gives the reach for the three pairs. For B1, B2, B3, B5 and B6 the
$3\sigma$ reach changes by factors between $0.98$ and $1.13$ with the looser pair and between $0.87$
and $1.07$ with the tighter pair. These changes are comparable with the differences between the
single classifier and the ensemble of Sec.~\ref{sec:variations}. B4 alone responds clearly: its reach
changes by factors of $1.21$--$1.29$ with the looser pair and $0.84$--$0.96$ with the tighter one,
because its narrow diphoton peak places very pure signal events at the far tail of the score. In the
median over all benchmarks the reach changes by factors of $1.04$ and $0.98$. A choice made after
seeing these numbers would thus gain about $2\%$ in the median and would be tuning; we keep the
frozen thresholds.

\begin{table*}[t]
	\caption{Branching ratio (in units of $10^{-3}$) at which the median pseudo-experiment reaches
		$3\sigma$ and $5\sigma$, for the frozen thresholds (top $1\%$ and $0.1\%$) and for a looser and a tighter
		pair, each calibrated with its own null. The last row gives the value of $T$ that corresponds to
		$3\sigma$ and $5\sigma$.\label{tab:thresholds}}
	\centering
\begin{tabular}{llcccccc}
\hline\hline
 & & \multicolumn{2}{c}{1\% / 0.1\%} & \multicolumn{2}{c}{2\% / 0.2\%} & \multicolumn{2}{c}{0.5\% / 0.05\%} \\
benchmark & & $3\sigma$ & $5\sigma$ & $3\sigma$ & $5\sigma$ & $3\sigma$ & $5\sigma$ \\
\hline
B1 $h\to aa\to 4b$ & $m_a=15$ GeV & 3.7 & 4.6 & 4.2 & 5.2 & 3.3 & 4.2 \\
 & $m_a=30$ GeV & 4.3 & 5.2 & 4.5 & 5.7 & 3.7 & 4.7 \\
 & $m_a=50$ GeV & 3.8 & 5.3 & 4.0 & 5.8 & 3.7 & 5.0 \\
B2 $h\to aa\to b\bar b\tau\tau$ & $m_a=15$ GeV & 10.3 & 11.5 & 10.4 & 11.8 & 10.3 & 11.5 \\
 & $m_a=30$ GeV & 11.1 & 12.9 & 11.1 & 12.9 & 10.9 & 12.6 \\
 & $m_a=50$ GeV & 8.5 & 10.8 & 8.4 & 11.2 & 8.5 & 10.8 \\
B3 $h\to aa\to 4g$ & $m_a=15$ GeV & 5.0 & 5.7 & 5.1 & 6.1 & 5.1 & 5.6 \\
 & $m_a=30$ GeV & 5.8 & 7.2 & 6.5 & 8.1 & 6.3 & 7.5 \\
 & $m_a=50$ GeV & 11.3 & 16.9 & 12.2 & 19.2 & 11.8 & 16.8 \\
B4 $h\to aa\to \gamma\gamma gg$ & $m_a=15$ GeV & 1.6 & 2.2 & 1.9 & 2.7 & 1.3 & 1.8 \\
 & $m_a=30$ GeV & 1.4 & 2.0 & 1.7 & 2.8 & 1.3 & 1.8 \\
 & $m_a=50$ GeV & 1.6 & 2.3 & 2.1 & 2.9 & 1.4 & 1.9 \\
B5 dark shower & $r_{\rm inv}=0$ & 6.7 & 8.1 & 6.5 & 8.6 & 7.1 & 8.2 \\
 & $r_{\rm inv}=0.3$ & 8.6 & 11.0 & 9.0 & 11.3 & 8.4 & 10.7 \\
B6 $h\to\chi_2\chi_1$ & $\Delta m=10$ GeV & 3.5 & 4.3 & 3.5 & 4.9 & 3.3 & 4.1 \\
 & $\Delta m=40$ GeV & 5.1 & 6.4 & 5.2 & 6.3 & 5.1 & 6.3 \\
\hline
$T$ at $3\sigma$, $5\sigma$ & & 2.87 & 4.69 & 2.81 & 4.59 & 2.99 & 4.86 \\
\hline\hline
\end{tabular}

\end{table*}

\bibliography{references}

\end{document}